\documentclass[aps,prx,reprint,amsmath,amssymb,nofootinbib,notitlepage]{revtex4-2}
\usepackage{tikz,booktabs}
\usetikzlibrary{calc,arrows.meta,positioning}
\usepackage{hyperref}
\definecolor{ink}{HTML}{152F4A}
\definecolor{sea}{HTML}{007770}
\definecolor{amber}{HTML}{BA481B}
\definecolor{sky}{HTML}{386DA7}
\definecolor{grid}{HTML}{CFDBE1}
\definecolor{light}{HTML}{ECF5F5}
\hypersetup{colorlinks=true,linkcolor=sea,citecolor=sea,urlcolor=sea,
 pdftitle={Exponential Separations in the Cost of Parameterized Quantum Circuits},
 pdfauthor={V. Armaos and Athanassios A. Argiriou}}
\newcommand{\ket}[1]{\lvert #1\rangle}
\newcommand{\bra}[1]{\langle #1\rvert}
\newcommand{\op}[1]{\lVert #1\rVert_{\rm op}}
\newcommand{\one}[1]{\lVert #1\rVert_1}
\newcommand{\tr}{\operatorname{tr}}
\newcommand{\sgn}{\operatorname{sgn}}

\newcommand{\key}[1]{\textit{#1}\enspace}
\newcommand{\refdoi}[2]{\href{https://doi.org/#1}{#2}}
\newcommand{\arxiv}[1]{\href{https://arxiv.org/abs/#1}{arXiv:#1}}
\newcommand{\kw}{K_H^{[b]}}
\newcommand{\kt}{K_H^{(t)}}
\newcommand{\cw}{K_*^{[b]}}
\newcommand{\ct}{K_*^{(t)}}
\newcommand{\eff}{r_{\rm eff}}
\newcommand{\rate}{\mathcal R_\alpha}
\newcommand{\Pzero}[1]{\ket{0^{#1}}\bra{0^{#1}}}

\newcommand{\floor}[1]{\lfloor #1\rfloor}
\newcommand{\ceil}[1]{\lceil #1\rceil}
\newcommand{\cutoff}{\ell_\alpha}
\newcommand{\rmin}{r_{\mathrm{min}}}
\newcommand{\act}{\chi}
\newcommand{\meanpow}{g}
\begin{document}
\title{Exponential Separations in the Cost of Parameterized Quantum Circuits}
\author{V. Armaos}
\author{Athanassios A. Argiriou}
\email[Corresponding author: ]{athanarg@upatras.gr}
\affiliation{Laboratory of Atmospheric Physics, Department of Physics,
University of Patras, Patras, Greece}
\begin{abstract}
How a quantum circuit implements the identity can change the
cost of an entire evolution exponentially. We minimize the
number of controlled-NOT (CNOT) gates in a single circuit
with a fixed CNOT sequence for all real angles. For any
nonscalar Hamiltonian, we derive a lower bound from its
eigenvalues alone. The bound holds
in every basis and limits the fraction of a requested
evolution that a variational circuit can follow at a Clifford
point. For a single product observable we also exhibit
a tight trade-off between CNOTs and the number of
coefficients needed to evaluate a local gradient by
explicit expansion. For a phase rotation on $m$ qubits
conditioned on $m-1$ zero bits, the exact minimum
is $2^{m-1}$ if the single-qubit gates are Clifford at zero
and vary at most linearly near zero. Under the same conditions
an $n$th-order qubit excitation requires exactly
$2^{2n-1}+4n-4$ CNOTs, giving 12 for a double excitation.
Both minima hold with arbitrarily many clean ancillas
returned exactly to zero. For the conditional rotation,
allowing square-root changes
reduces the minimum to $\Theta(2^{m/2})$. Allowing a linear
number of non-Clifford gates at zero gives $\Theta(m)$ CNOTs
with linear control. We determine the optimal exponential
rate for sublinear non-Clifford budgets and show when
greater control sensitivity helps at finite accuracy.
\end{abstract}
\maketitle

\section{How does the circuit implement the identity?}\label{sec:intro}

An adaptive variational algorithm adds a rotation to a
circuit and starts its angle at zero~\cite{qeb,armaos}.
The new block leaves every state unchanged. A compiler
can implement it with Pauli rotations that vanish at zero,
or with a fixed computation and its inverse surrounding
the variable gates. Both choices give the identity. Can
they require different numbers of entangling gates when
the optimizer starts changing the angle?

The difference can be exponential, even with linear
angle dependence in both circuits. Let $m$ be the number
of data qubits and $\theta$ the real evolution angle.
Consider the unitary $U_*(\theta)$, generated by $H_*$.
It rotates the first qubit about the Pauli $Z$ axis when
the other $m-1$ qubits are in the all-zero state
$\ket{0^{m-1}}$.
\begin{equation}
 U_*(\theta)=e^{-i\theta H_*},\qquad
 H_*=Z\otimes\Pzero{m-1}.
 \label{eq:target}
\end{equation}
Let $k$ count all CNOTs in the circuit. We fix their order
and wire assignments for all $\theta$ and vary only the
single-qubit settings. The circuit must act correctly on
every data input. Our constructions use no ancillas.
The exact minima hold with any number of clean ancillas
returned to zero.

\begin{figure*}[t]
\centering
\begin{tikzpicture}[font=\sffamily\footnotesize,ink,
 dot/.style={circle,fill=sky,inner sep=1.65pt},
 box/.style={rectangle,fill=amber,inner sep=1.62pt},
 cross/.style={rectangle,fill=sea,rotate=45,inner sep=1.65pt}]
\def\regularline{(6,5.000000)(8,7.000000)(10,9.000000)(12,11.000000)(14,13.000000)(16,15.000000)(18,17.000000)(20,19.000000)(22,21.000000)(24,23.000000)}
\def\regularpoints{6/5.000000,8/7.000000,10/9.000000,12/11.000000,14/13.000000,16/15.000000,18/17.000000,20/19.000000,22/21.000000,24/23.000000}
\def\twoline{(6,4.584963)(8,5.584963)(10,6.584963)(12,7.584963)(14,8.584963)(16,9.584963)(18,10.584963)(20,11.584963)(22,12.584963)(24,13.584963)}
\def\twopoints{6/4.584963,8/5.584963,10/6.584963,12/7.584963,14/8.584963,16/9.584963,18/10.584963,20/11.584963,22/12.584963,24/13.584963}
\def\fixedline{(6,5.459432)(8,6.523562)(10,7.129283)(12,7.554589)(14,7.882643)(16,8.149747)(18,8.375039)(20,8.569856)(22,8.741467)(24,8.894818)}
\def\fixedpoints{6/5.459432,8/6.523562,10/7.129283,12/7.554589,14/7.882643,16/8.149747,18/8.375039,20/8.569856,22/8.741467,24/8.894818}
\begin{scope}[x=.35cm,y=.195cm]
\node[anchor=west,font=\sffamily\bfseries\small] at (3.15,26) {(a) \quad Circuits for the conditional phase};
\foreach \y in {4,8,12,16,20,24}{
 \draw[grid] (6,\y)--(24,\y);
 \node[left] at (6,\y) {$2^{\y}$};}
\foreach \x in {6,10,14,18,22,24}{
 \draw[grid] (\x,4)--(\x,3.55);
 \node[below] at (\x,3.65) {\x};}
\draw (6,24)--(6,4)--(24,4);
\node[rotate=90] at (3.45,14) {CNOT count};
\node at (15,.95) {Qubits $m$};
\draw[sky,line width=1.05pt] plot coordinates {\regularline};
\draw[amber,line width=1.05pt] plot coordinates {\twoline};
\draw[sea,line width=1.05pt] plot coordinates {\fixedline};
\foreach \x/\y in \regularpoints \node[dot] at (\x,\y) {};
\foreach \x/\y in \twopoints \node[box] at (\x,\y) {};
\foreach \x/\y in \fixedpoints \node[cross] at (\x,\y) {};
\foreach \x/\y/\s/\c/\k in {7/22.15/{Linear, Clifford at zero}/sky/dot,7/19.85/{Square root, Clifford at zero}/amber/box,7/17.05/{Linear, fixed control test}/sea/cross}{
 \node[\k] at (\x,\y) {};
 \node[\c,anchor=west,fill=white,inner sep=.65pt] at (\x+.4,\y) {\s};}
\end{scope}
\begin{scope}[xshift=11.15cm,yshift=.78cm,x=1.54cm,y=3.9cm]
\node[anchor=west,font=\sffamily\bfseries\small] at (-.73,1.10) {(b) \quad Optimal exponent for exact synthesis};
\foreach \i/\q/\p in {0/4/25,1/3/33,2/2/50,3/1/100}{
 \shade[top color=light,bottom color=sky!\p!light] (\i,0) rectangle (\i+1,1);
 \draw[white,thick] (\i,0)--(\i,1);
 \node at (\i+.5,.8) {$q=\q$};}
\foreach \y/\s in {0/0,.25/0.25,.5/0.5,.75/0.75,1/1}
 {\node[left] at (0,\y) {\s}; \draw[white,opacity=.56](0,\y)--(4,\y);}
\foreach \i/\s in {0/{1/5},1/{1/4},2/{1/3},3/{1/2},4/1}
 \node[below] at (\i,-.017) {$\s$};
\foreach \i/\q in {0/4,1/3,2/2}
 \node at (\i+.5,.43) {$\dfrac{1-\sigma}{\q}$};
\node[ink] at (3.5,.43) {$1-\sigma$};
\draw[ink,thin] (0,0) rectangle (4,1);
\node[dot,draw=white,inner sep=2.3pt] at (4,0) {};
\node[box,draw=white,inner sep=2.2pt] at (3,0) {};
\node[cross,draw=white,inner sep=2.2pt] at (4,1) {};
\node[rotate=90] at (-.61,.5) {Width fraction $\sigma$};
\node at (2,-.1525) {Control exponent $\alpha$};
\end{scope}
\end{tikzpicture}%%
\caption{\label{fig:regimes}\textbf{Three exact implementations of the same rotation.}
(a) CNOT counts of explicit ancilla-free circuits for Eq.~\eqref{eq:target}.
At 20 qubits they use $524\,288$, $3\,072$, and $380$ CNOTs.
The first count is the exact minimum under its constraints.
The other two constructions attain the optimal scaling.
(b) Exact synthesis with $K$ the minimum CNOT count and
$R=\lim_{m\to\infty}m^{-1}\log_2 K$ its exponent. The
displacement of the single-qubit settings scales as
$O(|\theta|^\alpha)$ near zero. The limiting width fraction $\sigma$ specifies how much
of the encoded register is available for Pauli mixing at zero. Bands of constant $q=\lfloor 1/\alpha\rfloor$
have equal plot widths and show the rate $R=(1-\sigma)/q$.
The three markers correspond to the constructions in (a).}
\end{figure*}
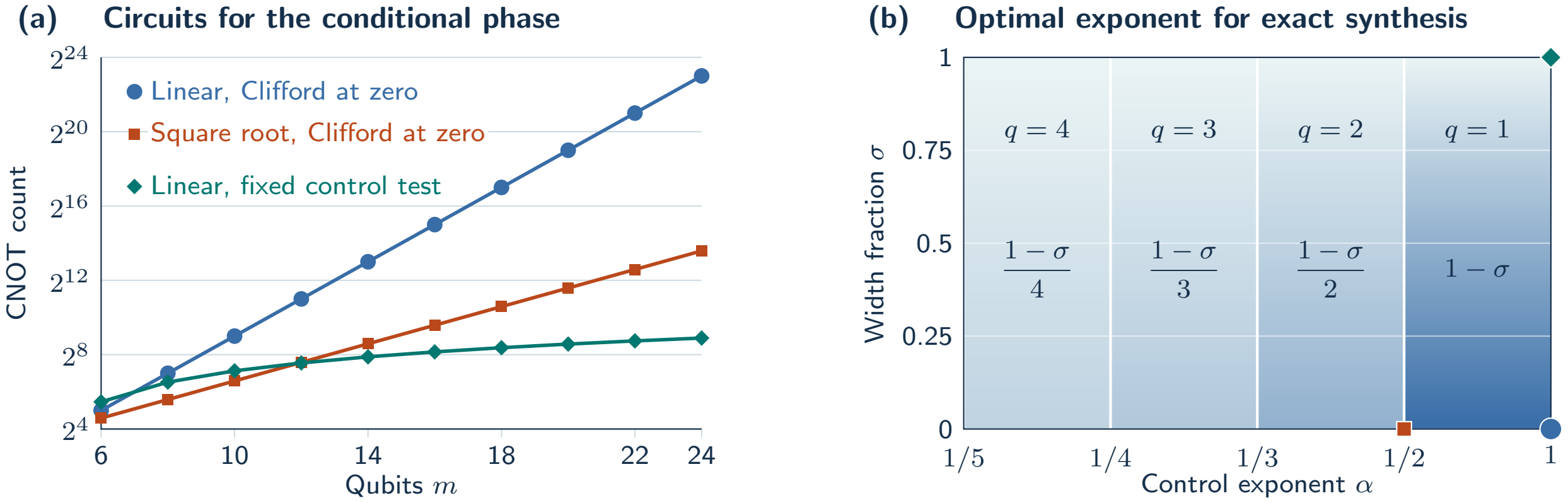

If every single-qubit gate is Clifford at zero and changes
by $O(|\theta|)$ near zero, the minimum is exactly
$2^{m-1}$ CNOTs. If a linear number of non-Clifford
gates may remain at zero, $\Theta(m)$ CNOTs suffice
with the same regularity. At 20 qubits the first choice
requires $524\,288$ CNOTs and the second admits a circuit
with $380$ [Fig.~\ref{fig:regimes}(a)]. Keeping the Clifford
initialization but allowing changes of order
$\sqrt{|\theta|}$ gives a third regime, $\Theta(2^{m/2})$.

\key{A bound before compilation.}
Could we avoid the exponential cost by changing basis?
Theorem~1 applies to \emph{every} nonscalar Hamiltonian
$H$. For example, if $H$ differs from a scalar by a
matrix of rank $r$, then under Clifford initialization
and linear control every exact implementation obeys
\[
 k\ \ge\ 2^m/r-1-m .
\]
This test needs no eigenvectors or Pauli expansion. For
Eq.~\eqref{eq:target}, the sharper spectral bound gives
$k\ge 2^{m-1}-m$ in every basis, even if a basis change
were free.

\key{An exact count for excitations.}
An excitation of order $n\ge1$ acts on $m=2n$ data qubits
and rotates the subspace spanned by $\ket{0^n1^n}$ and
$\ket{1^n0^n}$. We prove an exact minimum of $2^{2n-1}+4n-4$
CNOTs under Clifford initialization and individual gate
displacements $o(\sqrt{|\theta|})$, meaning each
displacement divided by $\sqrt{|\theta|}$ tends to zero.
This includes linear settings. In particular, the 12-CNOT double excitation of
Shaik~\cite{shaik} is optimal in this class. The unrestricted
minimum remains open.

\subsection{Why a compiler might choose Clifford initialization}

Cheng \emph{et al.}~\cite{cheng} use simulated annealing to
search the Clifford settings of a variational circuit for
a low-energy starting state. Mitarai \emph{et al.}~\cite{mitarai}
compute first and second derivatives around a Clifford
point to build a quadratic model of the energy. They
benchmark variational circuits for hydrogen chains on
up to 48 qubits. Both approaches exploit a point at
which the circuit admits efficient classical calculations.

A compiler can always abandon a Clifford implementation
after screening the gradients. What if the optimizer
takes its step in the same circuit in which it computed
them? Even an optimal choice of parameter velocities
can then miss nearly all of the desired direction.
For example, consider the 20-qubit conditional rotation
with a budget of 380 CNOTs. At a gatewise Clifford
point, the best variational update captures at most
$400/524\,288$ of the squared target velocity in the
Hilbert--Schmidt metric. A different initialization
implements the entire evolution with the same budget
(Fig.~\ref{fig:regimes}). Section~\ref{sec:variational}
derives this bound and gives a separate example where
the performance measure is the initial rate of decrease
of one measurable energy.

Consider screening a candidate excitation at the end of a
variational circuit. The input $\ket\psi$ can be the output
of a non-Clifford state preparation. With Clifford gates
at zero, the compiler can verify the block and prepare
its gradient measurement without simulating that state.

\key{Verify the starting point.}
Propagate the $2m$ Pauli generators $X_i,Z_i$ through
the block at zero, where a subscript $i$ indicates the
wire on which the Pauli acts. Each remains a single signed Pauli
string~\cite{clifford,prop}. If all return unchanged, the
block commutes with the full matrix algebra and hence is
the identity up to phase. Each one- or two-qubit Clifford
updates at most two sites per string. For a block of $g$
gates, verification takes $O(mg)$ such updates and $O(m^2)$
bits of storage. On four qubits there are just eight
generator images to check.

\key{Compile the gradient.}
For a local rotation $e^{-ic\theta Q}$ about a Pauli axis
$Q$, let $c$ be its angle coefficient and $V$ the preceding
prefix at zero. Put
$Q'=V^\dagger QV$. Since the block closes at zero, this
slot contributes
\[
 ic\langle\psi|[Q',P]|\psi\rangle
\]
to the initial slope of a Pauli observable $P$, where
$[Q',P]=Q'P-PQ'$ is the commutator. The compiler can
discard commuting pairs. Each remaining
pair gives one signed Pauli expectation times $2c$.
A general differentiable local gate can use the span of
all three propagated axes, with a separate coefficient
for each. Identical observables can be combined before
measurement.

\key{A four-qubit example.}
Take the diagonal part of an energy observable on four
orbitals, $B=\sum_i h_i Z_i+\sum_{i<j}J_{ij}Z_iZ_j$,
with one-wire coefficients $h_i$ and two-wire coefficients
$J_{ij}$. For the double excitation between $a=0011$ and
$b=1100$, the generator $H_{\rm ex}$ in Eq.~\eqref{eq:exc}
has eight full-weight strings of Pauli $X$ and $Y$. Of the $8\times10=80$ pairs, all 48 with
$Z_iZ_j$ commute. The other 32 reduce to eight distinct
Pauli labels. They can all be read out in one basis.
Write $B_x=\langle x|B|x\rangle$ for the diagonal entry
on computational basis word $x$. Then
\[
 i[H_{\rm ex},B]=(B_b-B_a)
       (\ket a\bra b+\ket b\bra a).
\]
Apply three CNOTs from the first wire to the others and
a Hadamard on the first wire. The difference of the
probabilities of $0011$ and $1011$, multiplied by
$B_b-B_a$, gives the gradient at zero.

For comparison, let $f(\theta)$ be the expectation of $B$
after the excitation. Only the two selected populations
change, so $f$ is a linear combination of $1$, $\cos 2\theta$
and $\sin 2\theta$. Thus $f'(0)=f(\pi/4)-f(-\pi/4)$~\cite{shifts}.
Running the fixed 12-CNOT block at the two angles uses
two settings with 12 CNOTs each. The direct readout uses
one setting with three CNOTs after the same preparation.
This comparison counts settings and gates per circuit.
Shot requirements depend on the state and estimator.
Clifford propagation makes the commutator calculation
simple. The single measurement basis follows from the
specific excitation and observable and can also be found
directly from their matrices.

The same property that simplifies propagation limits
synthesis. At a Clifford initialization with linear
control, only individual gate
changes contribute at first order. The circuit must expose
every required Pauli direction somewhere along its
implementation of the identity. A non-Clifford prefix
can spread one direction over many strings. Square-root
changes offer a different route, since a product of two
changes can then contribute at first order.

\subsection{Relation to previous work}

\key{Parameterized circuits and Pauli networks.}
Van de Wetering \emph{et al.}~\cite{params} minimize the
number of parameters for Clifford circuits with parameterized
phase gates under single-use and reparameterization
assumptions. Our circuits have one input angle, which can
enter many gates through different functions. Parity
networks synthesize prescribed binary parities in CNOT
and phase circuits~\cite{parity}. Pauli networks extend
this idea to prescribed rotations, with freedom to exploit
commutation and share Clifford gates~\cite{networks}.
Here the compiler is free to choose the rotations.
Theorem~1 constrains their collective action even before
a list of Pauli axes has been chosen.

\key{Multicontrolled gates.}
A uniformly controlled rotation can visit all control
parities in Gray order~\cite{gray}. For the special case
of a single active control word, linear-size decompositions
of multicontrolled $SU(2)$ gates are available without
ancillas~\cite{vale,zb}. Both approaches implement
Eq.~\eqref{eq:target}. We ask which features of the
zero-angle circuit make the linear cost possible and how
the minimum changes as those resources are limited.

\key{Geometric control.}
Geometric approaches to circuit complexity relate gate
cost to distances between unitaries~\cite{nielsen}.
In nonholonomic control, a direction first reached by a
bracket of length $d$ has scale $u^d$ in privileged
coordinates for small control length $u$~\cite{jean}.
This suggests the thresholds $1/d$ below. Our controls
are displacements of gates in a fixed sequence. We prove
the thresholds by expanding the circuit and constructing
exact rotations at finite angles.

\key{Resources of an implementation.}
Quantum resource theories specify free operations and
quantify resources of states or channels~\cite{resources,magic}.
The identity itself has zero minimum $T$ count~\cite{nullity}.
We count non-Clifford gates in the particular implementation
of the identity that must also support the rest of the
evolution. We include all gates used to isolate the rotating
subspace, whereas query bounds for Hamiltonian simulation
assume access to a specified encoding~\cite{low}.

\section{Circuit model and resources}\label{sec:model}

\subsection{Which controls are allowed?}

Use $m\ge2$ labeled qubits, all-to-all connectivity, arbitrary
single-qubit unitaries and a fixed ordered list of $k$ CNOTs.
We allow no measurements or free permutations. The
default model has no ancillas. Section~\ref{sec:clean}
specifies which exact results extend to clean ancillas.
For unitaries $V,W$, the distance up to global phase is
$\rho(V,W)=\min_{\phi\in\mathbb R}\op{V-e^{i\phi}W}$,
where $\op{\cdot}$ is the operator norm. We use $I$
for the identity operator. Choose a scalar shift of the
Hermitian generator $H$ and normalize it so $\op H=1$.
Write $C(\theta)$ for the circuit unitary and $V_j(\theta)$
for its $j$th single-qubit gate. Require $C(0)$ to be
proportional to $I$ and impose, for all real $\theta$,
\begin{align}
 \rho(C(\theta),e^{-i\theta H})&\le\epsilon,\label{eq:approx}\\
 A(\theta):=\sum_j\rho(V_j(\theta),V_j(0))
   &\le L|\theta|^\alpha .\label{eq:control}
\end{align}
Here $\epsilon\in[0,1/4]$ is the allowed unitary error.
The sum $A(\theta)$ measures aggregate local displacement,
with sensitivity bound $L\ge1$ and regularity exponent
$0<\alpha\le1$. The CNOT count excludes the classical cost
of computing the settings.

A rotation $e^{-iuZ}$ with exponent $u$ has distance
$|u|+O(|u|^3)$ from the identity near zero. Dividing the rotation into a hundred
equal pieces therefore leaves its leading contribution to
$A$ unchanged. At $\alpha=1$, $L$ bounds the aggregate change
per unit angle from zero. At $\alpha=1/2$ the same ratio can
diverge. This condition refers to the physical parameter in
$e^{-i\theta H}$. It constrains neither the time taken to change
a setting nor its variation between two nonzero angles.
In particular, $L$ bounds the aggregate displacement in
unitary space. Converting it to a pulse duration, energy,
bandwidth, or calibration precision would require a model
of the device.

\subsection{Counting the gates left at zero}

A Clifford conjugates each Pauli string to another Pauli
string up to sign. Let $t_0$ count the single-qubit gates
whose settings at zero are non-Clifford. For example,
$e^{-i\theta Z}$ contributes zero, whereas a fixed
$T=\operatorname{diag}(1,e^{i\pi/4})$ contributes one
even if a later $T^\dagger$ cancels it. Let $t$ be the allowed budget for $t_0$ and
write $\kt(\alpha,L,\epsilon)$ for the minimum $k$ subject
to $t_0\le t$. This count concerns the
chosen implementation at one parameter value. It is distinct
from a fault-tolerant $T$ count for synthesizing the final unitary.

To measure how much of the register those gates affect,
consider a prefix $U$ of $C(0)$. A local Pauli $P$ inserted
there acts in the input frame as $U^\dagger P U$. Under
Clifford conjugation it remains a Pauli. Under a general gate
it can become a linear combination of Paulis~\cite{prop}.
Define the \emph{width} $b_0$ as the smallest $b$ for which
a single Clifford $W_0$ gives, at every prefix and for every
one-site Pauli,
\begin{equation}
 W_0 U^\dagger P U W_0^\dagger=B_{U,P}\otimes Q_{U,P}.
 \label{eq:width}
\end{equation}
Here $B_{U,P}$ is a unitary on $b$ encoded qubits and $Q_{U,P}$
is a Pauli string on the remaining $m-b$ qubits. The Clifford
$W_0$ chooses coordinates for the proof. It costs no gates because
it is never executed.

Width zero means that every gate is Clifford at zero. A sequence
of rotations on one wire followed by its inverse can have large
$t_0$ and width one. The converse is limited by the return to
the identity. We prove in Appendix~\ref{app:closure} that
\begin{equation}
                   b_0\le\min(t_0,m).
 \label{eq:closure}
\end{equation}
If every non-Clifford gate at zero sends some Pauli axis to a
signed axis, the stronger $b_0\le\floor{t_0/2}$ holds. This
includes circuits of Clifford gates and rotations about
Pauli axes.

For an allowed width $b$, write $\kw(\alpha,L,\epsilon)$
for the minimum $k$ subject to $b_0\le b$ in place of
$t_0\le t$. In either cost function a star in the subscript
specifies $H=H_*$ from Eq.~\eqref{eq:target}.

\subsection{How many changes can produce a rotation?}

Put $q=\floor{1/\alpha}$, the largest degree that can
affect the first-order signal. A term of degree $j$
contains $j$ local changes and is $O(|\theta|^{j\alpha})$
for each fixed circuit.
Only orders $1$ through $q$ can contribute to the generator
at first order in $\theta$. In particular, making $L$ larger
cannot increase the number of available orders.

\section{Basis-independent bounds from the spectrum}\label{sec:lower}

\subsection{From eigenvalues to a CNOT lower bound}

The same spectrum can describe a diagonal Hamiltonian
or a dense matrix in the computational basis. We first
bound how few Pauli coefficients any such matrix can
have. We then bound how much of that support a circuit
can reach as it implements the identity. Both steps allow
an arbitrary choice of the energy zero.

Let $D=2^m$ be the data Hilbert-space dimension and
let $H$ be nonscalar. Write $H^\circ=H-I\tr(H)/D$ for
its traceless part. For a nonzero operator $G$, let
$\eff(G)$ be its effective rank. We minimize this
quantity and the trace norm over real scalar shifts $a$
of $H$, as follows.
\begin{align}
 \eff(G)&=\frac{\one G^2}{\|G\|_F^2},&
 \rmin&=\min_{a\in\mathbb R}\eff(H-aI),\label{eq:rank}\\
 \nu&=\min_{a\in\mathbb R}\one{H-aI},&
 \act(H)&=\frac{D\|H^\circ\|_F^2}{\nu^2}.\label{eq:chi}
\end{align}
Here $\|\cdot\|_1$ is the sum of singular values and
$\|\cdot\|_F$ is the Frobenius norm. The quantity
$\act(H)$ measures spectral concentration after removing
the scalar part. The effective rank is at most the ordinary
rank by Cauchy--Schwarz. Both $\rmin$ and $\act$ are
unchanged by any basis change, scalar shift or nonzero
rescaling. One can compute $\nu$ by shifting by a spectral
median. For $\rmin$ it suffices to try the distinct
eigenvalues. Between consecutive eigenvalues the trace norm
is affine, and the Frobenius norm is convex. Their ratio
$\|H-aI\|_F/\one{H-aI}$ is thus largest at an endpoint.
At infinity its limit is $1/\sqrt D$, the smallest possible
value.

\textbf{Theorem 1 (basis-independent spectral bound).}\enspace
For any unitary $V$, let $M_\circ(VHV^\dagger)$ count the
nonzero Pauli coefficients other than identity. Then
\begin{equation}
 \boxed{ M_\circ(VHV^\dagger)\ \ge\ \act(H)\
             \ge\ D/\rmin-1 .}
 \label{eq:support}
\end{equation}
For every $V$, any fixed CNOT sequence implementing
$e^{-i\theta VHV^\dagger}$ exactly for all real $\theta$
with $\alpha>1/2$ and $t_0\le t$ satisfies
\begin{equation}
 \boxed{ k\ \ge\ \frac{[\act(H)-m]_+}{\meanpow(t)} ,}
 \label{eq:sharp}
\end{equation}
where $[x]_+=\max(x,0)$, $\meanpow(0)=1$, and for $t\ge1$
\begin{equation}
 \meanpow(t)=\frac{1}{t}\sum_{j=0}^{t-1}3^{\min(j,t-j)} .
 \label{eq:growth}
\end{equation}
Equation~\eqref{eq:sharp} holds also if every local displacement is
$o(\sqrt{|\theta|})$ for each fixed circuit.

\key{Proof.}
In any basis the coefficient of a Pauli string $P$ is
$c_P=\tr(PH)/D$. These coefficients satisfy
$\sum_{P\ne I}|c_P|^2=\|H^\circ\|_F^2/D$ by orthogonality.
For $P\ne I$, trace duality gives
$D|c_P|=|\tr[P(H-aI)]|\le\one{H-aI}$ for every $a$.
Minimizing gives the first inequality in Eq.~\eqref{eq:support}.
For $G=H-aI$, use $\nu\le\one G$ and
$\|H^\circ\|_F^2=\|G\|_F^2-|\tr G|^2/D$ to get the second.

To turn this into a gate count, assign weight
$|\tr(PH)|^2/\nu^2$ to each nonidentity label. The weights
sum to $\act(H)$. A set of pairwise anticommuting Paulis
has total weight at most one. Indeed, any real combination
of them with unit coefficient vector squares to identity
\cite{winter}, so trace duality against the median-shifted
generator applies to the whole set.

At first order every required label must occur in a
propagated local direction. With Clifford gates at zero the
initial local triples have weight at most $m$. Each CNOT
changes two anticommuting sets of labels, and each new
label must both enter and leave before the circuit closes.
Thus $k$ CNOTs can expose at most $m+k$ weight. With
non-Clifford gates, counting in several reference frames
and averaging gives $m+k\meanpow(t)$. Appendix~\ref{app:frames}
proves the count and the first-order assertion.

\textbf{Corollary (motion at any Clifford point).}\enspace
Let $C(0)=W$ with every gate Clifford there. Let $H$
be a nonscalar Hermitian operator. Suppose each
local displacement is $o(\sqrt{|\theta|})$ and, up to phase,
\[
 W^\dagger C(\theta)=I-i\theta H+o(|\theta|)
\]
in operator norm. Then $k\ge\act(H)-m$, even if $W$
is not the identity. In a multiparameter circuit the
same inequality holds along every path satisfying these
hypotheses.

\key{Proof.}
The expansion of $C(0)^\dagger C(\theta)$ in
Appendix~\ref{app:witness} still gives first-order coverage.
Mark the propagated local labels at every cut as in
Appendix~\ref{app:frames}. The initial and final sets can
differ, but each consists of $m$ anticommuting triples
and has weight at most $m$. Count membership changes
and add one visit for each endpoint at which a label is
present. Every label ever seen is counted at least twice.
Each CNOT contributes at most two units of weight to
the changes. Thus $2\act(H)\le 2m+2k$.

\key{A test using only rank.}
If $\operatorname{rank}(H-aI)\le r$ for some $a$, then
$\rmin\le r$. Combining Eqs.~\eqref{eq:support} and
\eqref{eq:sharp} gives
\[
 k\ge\frac{[2^m/r-1-m]_+}{\meanpow(t)} .
\]
Thus a polynomial rank and a sublinear budget $t=o(m)$
force $k\ge 2^{m-o(m)}$ under the hypotheses of
Theorem~1. No commutation assumption on the Pauli
terms is needed.

\key{Two examples.}
For a nontrivial rank-$r$ projector, $\act=D/\min(r,D-r)-1$.
A projector onto one computational state attains the
support bound with $D-1$ nonidentity labels. For $H_*$,
the eigenvalues $1,-1,0,\ldots,0$ give $\act=D/2$.
Writing $\ket0\bra0=(I+Z)/2$ on the controls yields just
$D/2$ strings, proving minimal support over \emph{all}
bases. For $m=20$ and $t=0$, Eq.~\eqref{eq:sharp} gives
a lower bound of $524\,268$ CNOTs in every basis. The
original basis permits an exact count of $524\,288$ by
tracking which of these strings can be local simultaneously.

\subsection{General regularity and finite accuracy}

At width $b$ we group coefficients by the Pauli label on
the last $m-b$ qubits in Eq.~\eqref{eq:width}. A whole group
can then be treated as one term. For a circuit containing $k$
CNOTs let $N$ bound the number of exposed local Pauli
directions. For a nonnegative integer $d$, let $h_d$
count subsets of at most $d$ directions in this bound.
\begin{equation}
 N=3(m+2k),\qquad h_d=\sum_{j=0}^{\min(d,N)}\binom Nj .
 \label{eq:hd}
\end{equation}
There are at most $m+2k$ single-qubit slots after combining
gates on each wire between incident CNOTs. Combining them
cannot increase the displacement, the count at zero, or the
width. Each slot supplies three Pauli directions.

\textbf{Spectral bound at order $d$.}\enspace
For any nonscalar normalized $H$, Eq.~\eqref{eq:approx} with
$\epsilon=0$ requires
\begin{equation}
 \boxed{\quad h_q\ge 2^{m-b}/\rmin .\quad}
 \label{eq:rankbound}
\end{equation}
For $\epsilon>0$, use the chosen representative with
$\op H=1$. Write $\eff=\eff(H)$ for its effective rank
and $s=\|H\|_F^2/\one H$ for its norm ratio, so
$1/\sqrt{\eff}\le s\le1$. For each integer $d\ge q$,
define an exponent $s_d$ and a test angle $x_d$.
\begin{equation}
 s_d=\frac{d+1}{\alpha(d+1)-1},\qquad
 x_d=\left(\frac{s}{64L}\right)^{s_d}.
 \label{eq:scale}
\end{equation}
Then
\begin{equation}
 \boxed{\quad h_d\ge\min\left\{
   \frac{2^{m-b}}{4\eff},
   \left(\frac{s x_d}{16\epsilon}\right)^2
 \right\}.\quad}
 \label{eq:finite}
\end{equation}
In both inequalities $b$ can be replaced by $\min(t,m)$
under a gate budget. The constants are independent of $m$,
$k$, and $d$. In particular the bound can be evaluated at
a given size by testing successive integers $k$.

\key{Proof idea.}
Express each gate as its setting at zero followed in the input
frame by a small correction. Expand the product of corrections.
A monomial of degree at most $d$ multiplies at most $d$ of
the $N$ directions. On the last $m-b$ qubits each direction
carries one Pauli label. Labels multiply modulo phases, so at
most $h_d$ distinct labels can occur. The operators on the
other qubits can be arbitrary.

Each label accounts for at most $2^{b-m}\one H^2$ of the
squared Frobenius norm of $H$.
For exact synthesis the terms above order $q$ disappear after
division by $\theta$ in the limit $\theta\to0$. This gives
Eq.~\eqref{eq:rankbound} without assuming differentiability of
any setting. With nonzero error, dividing by an arbitrarily
small angle would also magnify the error. Instead we test at
$x_d$, where the higher orders are small compared with the
signal. Projection onto the missed labels gives
Eq.~\eqref{eq:finite} (Appendix~\ref{app:witness}).

For instance, exact polynomial-size synthesis at fixed
$\alpha>0$ requires $t_0\ge m-\log_2\rmin-O(\log m)$.
Thus even a full-rank Hamiltonian can have an exponential
obstruction. If the sum of the absolute eigenvalues outside
the $r$ eigenvalues of greatest magnitude is at most a
fraction $\delta$ of the sum inside, Cauchy--Schwarz gives
$\rmin\le(1+\delta)^2r$. The same test applies after any
scalar shift.

\section{Matching circuits for two-level rotations}\label{sec:construction}

\textbf{Theorem 2 (exact synthesis).}\enspace
For fixed $\alpha$ and $L\ge\cutoff$, uniformly in $0\le b\le m$,
\begin{equation}
 \boxed{\cw(\alpha,L,0)=
 \Theta_\alpha\!\left(m+2^{(m-1-b)/q}\right).}
 \label{eq:exact}
\end{equation}
The threshold $\cutoff$ is a sufficient sensitivity
budget. One choice is $\cutoff=\pi^{1-\alpha}$ for $q=1$
and $\cutoff=64q^2$ otherwise. The lower bound holds for every
finite $L$ at each $m$, including $L$ growing with $m$.

For example, at zero width all $\alpha>1/2$ give the same
exponential cost. The drop at $1/2$ is sharp. A further drop
occurs at $1/3$, when a product of three changes can generate
a rotation [Fig.~\ref{fig:regimes}(b)]. Equation~\eqref{eq:closure}
implies the same limiting exponent $1/q$ under \emph{any}
sublinear budget $t=o(m)$. For polynomial CNOT count the
necessary width is $m-O(\log m)$.

For fixed $q$, $h_q\le(1+N)^q$. Moreover, a circuit for $H_*$
must connect all $m$ qubits. Across any disconnected cut put
the target and one control on opposite sides in $\ket{+}$,
with all other controls zero, where
$\ket{+}=(\ket0+\ket1)/\sqrt2$. At $\theta=\pi/2$ the two
Schmidt coefficients are both $1/\sqrt2$. The distance to
any product output is at least $\sqrt{2-\sqrt2}>1/4$.
Hence $k\ge m-1$. Together these inequalities prove the lower
bound in Theorem~2, since $\rmin\le2$. The upper bound
uses two ways of dividing the controls.

\subsection{Using fixed gates to remove controls}

Choose $p=\max(0,b-1)$ of the $m-1$ controls for the
fixed test and let $r=m-1-p$ count the remaining controls. For $p>0$, let $F$ apply $-iX$ on the target if
the first $p$ controls are zero. Let $G$ apply $e^{-i\theta Z/2}$
if the remaining $r$ controls are zero. In matrix order,
\begin{equation}
 U_*(\theta)=F^\dagger G^\dagger F G .
 \label{eq:outer}
\end{equation}
If one test fails, the other operation cancels. Otherwise
$XZX=-Z$ doubles the angle. At $p=0$ use just one full-angle
$G$. At $r=0$ the variable operation is a single local rotation.

The fixed operation costs $O(p)$ CNOTs without ancillas
\cite{zb}. The implementation of $G$ below is Clifford at
zero and closes there. Thus each prefix at zero is a Clifford
times an operation confined to the $p$ chosen controls and
the target. This gives width at most $b$. The fixed gates
contribute nothing to Eq.~\eqref{eq:control}.

\subsection{Using the regularity of the angle}

Consider a conditional $e^{-iyZ}$ on $r$ controls. In a cyclic
reflected Gray walk~\cite{gray}, apply $e^{-iyZ/2^r}$ at
each binary mask and toggle the target by a CNOT from the
bit that changes. For a control word $z\in\{0,1\}^r$
and a mask $w\in\{0,1\}^r$, write $w\cdot z$ for their
binary inner product. The resulting exponent is
\begin{equation}
 \frac{y}{2^r}\sum_{w\in\{0,1\}^r}(-1)^{w\cdot z}
       =y[z=0],
 \label{eq:gray}
\end{equation}
where brackets denote an indicator. This costs $2^r$ CNOTs for
$r>0$ and has displacement at most $|y|$.

\textbf{Corollary (exact count in the original basis).}\enspace
For $m\ge2$, suppose every local gate is Clifford at zero
and has displacement $o(\sqrt{|\theta|})$ there. Even
allowing clean ancillas (Sec.~\ref{sec:clean}), the minimum
CNOT count for one fixed sequence implementing
Eq.~\eqref{eq:target} exactly for all real angles is
\[
 \boxed{k_{\min}=2^{m-1}.}
\]
Equation~\eqref{eq:gray} attains the count with $r=m-1$ and
$y=\theta$. The key to the lower bound is that the first CNOT
can expose at most one new diagonal label
(Appendix~\ref{app:frames}).

\begin{figure}[tb]
\centering
\begin{tikzpicture}[x=1.025cm,y=-.62cm,font=\sffamily\footnotesize,ink,
 ga/.style={inner sep=1pt,draw=sea,text=sea,fill=light,minimum width=9.3mm,minimum height=5.4mm,rounded corners=1.5pt,line width=.65pt},
 gb/.style={ga,draw=amber,text=amber,fill=amber!5},
 gw/.style={ga,draw=ink,text=ink,fill=white,minimum width=9mm}]
\foreach \y/\s in {0/{Group 1},1/{Group 2},2/{Target}}{
 \node[anchor=east] at (.23,\y) {\s};
 \draw[line width=.56pt] (.25,\y)--(6.75,\y);}
\foreach \x/\y/\s/\c in {2/1/{$e^{ivY}$}/gb,3/0/{$e^{iuX}$}/ga,4/1/{$e^{-ivY}$}/gb,5/0/{$e^{-iuX}$}/ga}{
 \draw[line width=.63pt] (\x,\y)--(\x,2);
 \draw[line width=.86pt,fill=white] (\x,\y) circle(2.6pt);
 \node[\c] at (\x,2) {\s};}
\node[gw] at (1,2) {$W^\dagger$};
\node[gw] at (6,2) {$W$};
\end{tikzpicture}%%
\caption{\label{fig:comm}\textbf{Combining two control tests.}
Time runs from left to right. An open circle tests an entire
group for zero. The exponents $u$ and $v$ govern the
conditional $X$ and $Y$ rotations, respectively.
The single-qubit unitary $W$ aligns the commutator axis
with $Z$ and tends to the identity with the angle. Each group can be
divided again using the same circuit.}
\end{figure}
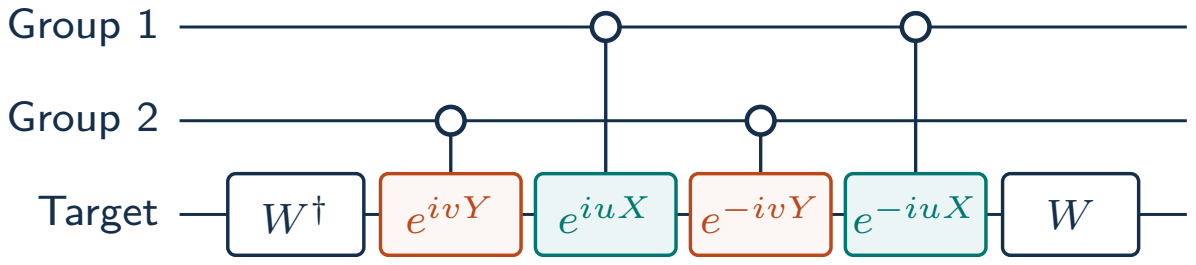

We can divide the same test into two shorter ones. Split the
controls into disjoint groups and apply conditional rotations
$A=e^{-iuX}$ and $B=e^{-ivY}$ on the respective groups.
The commutator $ABA^\dagger B^\dagger$ acts trivially if
either test fails. When both succeed, half its trace is
$1-2\sin^2 u\sin^2 v$. Thus $\sin u\sin v=\sin(y/2)$
gives exactly the required angle after an axis change
(Fig.~\ref{fig:comm}). At small $y$, both rotations can be
of order $\sqrt{|y|}$. This use of a balanced commutator
is related to the construction in the Solovay--Kitaev
algorithm~\cite{dn}. The same powers occur in the
ball-box theorem of geometric control~\cite{jean}. For
a small control length $\ell$, a direction first reached
by brackets of length $d$ has displacement of order $\ell^d$. Here we must
also realize the desired angle exactly with a fixed list of
CNOTs. The trace identity and the axis correction do this
without a small-angle approximation.

For order $d$, split $r$ controls into $d$ nearly equal groups
and recursively combine the tests. The rotation angles must be
chosen according to the number of groups below each node.
Appendix~\ref{app:tree} gives the angles, including when $d$ is
odd. The cost is $O(d^2 2^{\ceil{r/d}})$ CNOTs and the
displacement near zero is $O_d(|\theta|^{1/d})$, with
constants that can depend on the order $d$. Taking $d=q$
completes the proof of Theorem~2.

The three points of comparison in Fig.~\ref{fig:regimes}(a)
can now be reproduced directly. For even $m\ge4$, the Gray
walk uses $2^{m-1}$ CNOTs. Dividing the controls into groups
of sizes $m/2-1$ and $m/2$ gives $3\cdot2^{m/2}$. The
linear circuit uses Eq.~\eqref{eq:outer} with $p=m-1$
and the fixed operation in Appendix~\ref{app:fixed}.

\section{When does greater sensitivity help?}\label{sec:finite}

At a fixed absolute tolerance $\epsilon$, the identity itself
is a valid approximation for $|\theta|\le\epsilon$. The
circuit now has room to change its settings before a
nontrivial rotation becomes distinguishable. How much does
this change the cost?

Take the following limits, with logarithms to base two,
\begin{equation}
 \frac bm\to\sigma,\qquad
 \frac{\log_2 L}{m}\to\lambda,\qquad
 \frac{\log_2(1/\epsilon)}m\to\beta .
 \label{eq:limits}
\end{equation}
Here $\sigma\in[0,1]$ is the limiting width fraction,
$\lambda$ is the finite sensitivity exponent and $\beta$
is the accuracy exponent. We set $\log_2(1/0)=+\infty$
for exact synthesis.

\textbf{Theorem 3 (optimal CNOT exponent).}\enspace
Under the hypotheses of Theorem~2 and Eq.~\eqref{eq:limits},
\begin{align}
 \lim_{m\to\infty}\frac{\log_2\cw(\alpha,L,\epsilon)}m
    &=\rate(\sigma),\label{eq:rate}\\
 \rate(\sigma)&=\sup_{d\ge q}
 \frac{\min\{1-\sigma,\,2[\beta-s_d\lambda]_+\}}{d}.
 \label{eq:envelope}
\end{align}
The rate $\rate(\sigma)$ depends on $\lambda$ and $\beta$
through Eq.~\eqref{eq:envelope}. The supremum runs over
integer orders $d\ge q$, with $s_d$ from Eq.~\eqref{eq:scale}. Under a sublinear gate budget the
optimal exponent is $\rate(0)$. For any sequence of
generators with $\eff=2^{o(m)}$, the same $\rate(\sigma)$
is a lower bound on $\liminf m^{-1}\log_2(1+\kw)$.

Fix $d\ge q$. On indices with $\epsilon>0$, take logarithms
of Eq.~\eqref{eq:finite}. Since $\log_2(1/s)=o(m)$,
$\log_2 x_d=-s_d\lambda m+o(m)$. Using $h_d\le(1+N)^d$
and $h_d\ge1$ gives the $d$th term of Eq.~\eqref{eq:envelope}
as a lower bound on the $\liminf$ along these indices. If infinitely
many indices have $\epsilon=0$, then $\beta=\infty$. On
those indices Eq.~\eqref{eq:rankbound} gives
$h_d\ge h_q\ge 2^{m-b}/\rmin$, with $\rmin\le\eff=2^{o(m)}$.
This gives the same lower bound $(1-\sigma)/d$. Taking
the supremum proves the claim. For $\beta=\infty$,
Theorem~2 already attains the rate $(1-\sigma)/q$.

\subsection{Approximating a control test}

Instead of visiting every parity in Eq.~\eqref{eq:gray}, keep
a fixed list of $S$ binary masks $w_1,\ldots,w_S$. Let
$f(z)$ be their average parity sign on control word $z$,
and choose a bias tolerance $\delta>0$ so that
\begin{equation}
 f(z)=\frac1S\sum_{i=1}^{S}(-1)^{w_i\cdot z},\qquad
 |f(z)|\le\delta\quad(z\ne0).
 \label{eq:bias}
\end{equation}
At $z=0$, $f(z)=1$ exactly. Such small-bias lists~\cite{bias}
exist with $S=O((r+1)/\delta^2)$. Apply $e^{-iyZ/S}$
between computation and uncomputation of each parity.
The list is chosen once at compilation time. No sampling
is required during circuit execution.

In the approximate order-$d$ tree give \emph{each} leaf all
$r$ remaining controls, using that same list. On the desired
word the rotation is exact. On every other word, all leaves
are close to the identity. Since the deviation of a commutator
from identity is at most twice the product of the two deviations,
the resulting error is $O_d(\delta^d|\theta|)$.
Let $v$ be the upper bound on the absolute angle in a
stage and $k_d^{\rm var}(v)$ its variable CNOT cost.
Choosing the cheaper of exact and approximate leaves gives
\begin{equation}
 k_d^{\rm var}(v)=
 O_d\!\left(1+\min\{2^{r/d},m^2(v/\epsilon)^{2/d}\}\right).
 \label{eq:stagecost}
\end{equation}
This includes both copies when $p>0$. The full circuit
costs $O(p)+\sum_d k_d^{\rm var}(v_d)$, where $v_d$ is
the upper endpoint for each installed order. The fixed
test $F$ and its inverse in Eq.~\eqref{eq:outer} are shared
by all stages and paid for once.

\subsection{Matching all orders on one circuit}

For an order-$(d+1)$ construction, let $C_{d+1}$ be
the constant in its displacement bound
$C_{d+1}|\theta|^{1/(d+1)}$ near zero. It can take over from
order $d$ when
\begin{equation}
 |\theta|\ge (C_{d+1}/L)^{s_d}.
 \label{eq:switch}
\end{equation}
This is the same scale, up to constants for fixed order, at
which the lower bound probes order $d$. The preceding stage
therefore needs accuracy only up to this threshold.

Include order $q$ and each higher order allowed by $L$ up to a fixed
maximum order $d_{\max}$. For each angle, activate the highest order
whose threshold has been reached. The other stages receive
zero angle. We count the CNOTs of \emph{all} stages, including
those that implement the identity. The settings can jump
at a switching angle, as allowed by Eq.~\eqref{eq:control}.
Appendix~\ref{app:accuracy} proves that adding the stage costs
and increasing $d_{\max}$ attains Eq.~\eqref{eq:envelope}.

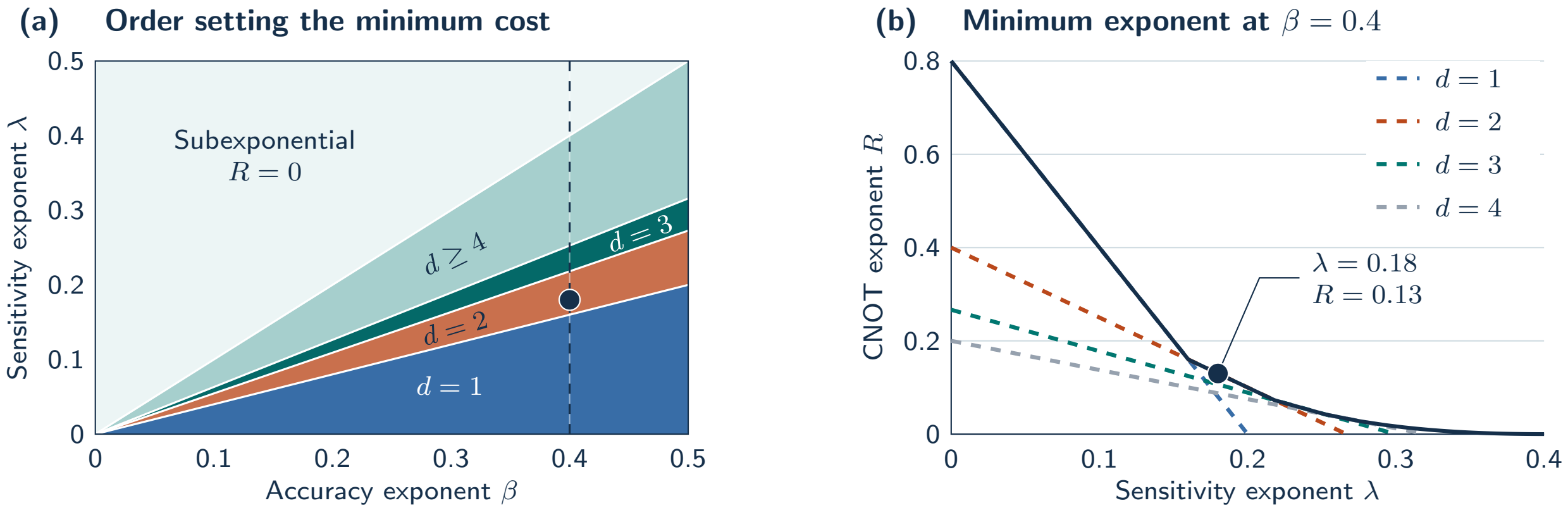
\begin{figure*}[t]
\centering
\begin{tikzpicture}[font=\sffamily\footnotesize,ink]
\def\envelope{
(0.000,0.8000000)(0.001,0.7960000)(0.002,0.7920000)(0.003,0.7880000)(0.004,0.7840000)(0.005,0.7800000)(0.006,0.7760000)(0.007,0.7720000)
(0.008,0.7680000)(0.009,0.7640000)(0.010,0.7600000)(0.011,0.7560000)(0.012,0.7520000)(0.013,0.7480000)(0.014,0.7440000)(0.015,0.7400000)
(0.016,0.7360000)(0.017,0.7320000)(0.018,0.7280000)(0.019,0.7240000)(0.020,0.7200000)(0.021,0.7160000)(0.022,0.7120000)(0.023,0.7080000)
(0.024,0.7040000)(0.025,0.7000000)(0.026,0.6960000)(0.027,0.6920000)(0.028,0.6880000)(0.029,0.6840000)(0.030,0.6800000)(0.031,0.6760000)
(0.032,0.6720000)(0.033,0.6680000)(0.034,0.6640000)(0.035,0.6600000)(0.036,0.6560000)(0.037,0.6520000)(0.038,0.6480000)(0.039,0.6440000)
(0.040,0.6400000)(0.041,0.6360000)(0.042,0.6320000)(0.043,0.6280000)(0.044,0.6240000)(0.045,0.6200000)(0.046,0.6160000)(0.047,0.6120000)
(0.048,0.6080000)(0.049,0.6040000)(0.050,0.6000000)(0.051,0.5960000)(0.052,0.5920000)(0.053,0.5880000)(0.054,0.5840000)(0.055,0.5800000)
(0.056,0.5760000)(0.057,0.5720000)(0.058,0.5680000)(0.059,0.5640000)(0.060,0.5600000)(0.061,0.5560000)(0.062,0.5520000)(0.063,0.5480000)
(0.064,0.5440000)(0.065,0.5400000)(0.066,0.5360000)(0.067,0.5320000)(0.068,0.5280000)(0.069,0.5240000)(0.070,0.5200000)(0.071,0.5160000)
(0.072,0.5120000)(0.073,0.5080000)(0.074,0.5040000)(0.075,0.5000000)(0.076,0.4960000)(0.077,0.4920000)(0.078,0.4880000)(0.079,0.4840000)
(0.080,0.4800000)(0.081,0.4760000)(0.082,0.4720000)(0.083,0.4680000)(0.084,0.4640000)(0.085,0.4600000)(0.086,0.4560000)(0.087,0.4520000)
(0.088,0.4480000)(0.089,0.4440000)(0.090,0.4400000)(0.091,0.4360000)(0.092,0.4320000)(0.093,0.4280000)(0.094,0.4240000)(0.095,0.4200000)
(0.096,0.4160000)(0.097,0.4120000)(0.098,0.4080000)(0.099,0.4040000)(0.100,0.4000000)(0.101,0.3960000)(0.102,0.3920000)(0.103,0.3880000)
(0.104,0.3840000)(0.105,0.3800000)(0.106,0.3760000)(0.107,0.3720000)(0.108,0.3680000)(0.109,0.3640000)(0.110,0.3600000)(0.111,0.3560000)
(0.112,0.3520000)(0.113,0.3480000)(0.114,0.3440000)(0.115,0.3400000)(0.116,0.3360000)(0.117,0.3320000)(0.118,0.3280000)(0.119,0.3240000)
(0.120,0.3200000)(0.121,0.3160000)(0.122,0.3120000)(0.123,0.3080000)(0.124,0.3040000)(0.125,0.3000000)(0.126,0.2960000)(0.127,0.2920000)
(0.128,0.2880000)(0.129,0.2840000)(0.130,0.2800000)(0.131,0.2760000)(0.132,0.2720000)(0.133,0.2680000)(0.134,0.2640000)(0.135,0.2600000)
(0.136,0.2560000)(0.137,0.2520000)(0.138,0.2480000)(0.139,0.2440000)(0.140,0.2400000)(0.141,0.2360000)(0.142,0.2320000)(0.143,0.2280000)
(0.144,0.2240000)(0.145,0.2200000)(0.146,0.2160000)(0.147,0.2120000)(0.148,0.2080000)(0.149,0.2040000)(0.150,0.2000000)(0.151,0.1960000)
(0.152,0.1920000)(0.153,0.1880000)(0.154,0.1840000)(0.155,0.1800000)(0.156,0.1760000)(0.157,0.1720000)(0.158,0.1680000)(0.159,0.1640000)
(0.160,0.1600000)(0.161,0.1585000)(0.162,0.1570000)(0.163,0.1555000)(0.164,0.1540000)(0.165,0.1525000)(0.166,0.1510000)(0.167,0.1495000)
(0.168,0.1480000)(0.169,0.1465000)(0.170,0.1450000)(0.171,0.1435000)(0.172,0.1420000)(0.173,0.1405000)(0.174,0.1390000)(0.175,0.1375000)
(0.176,0.1360000)(0.177,0.1345000)(0.178,0.1330000)(0.179,0.1315000)(0.180,0.1300000)(0.181,0.1285000)(0.182,0.1270000)(0.183,0.1255000)
(0.184,0.1240000)(0.185,0.1225000)(0.186,0.1210000)(0.187,0.1195000)(0.188,0.1180000)(0.189,0.1165000)(0.190,0.1150000)(0.191,0.1135000)
(0.192,0.1120000)(0.193,0.1105000)(0.194,0.1090000)(0.195,0.1075000)(0.196,0.1060000)(0.197,0.1045000)(0.198,0.1030000)(0.199,0.1015000)
(0.200,0.1000000)(0.201,0.0985000)(0.202,0.0970000)(0.203,0.0955000)(0.204,0.0940000)(0.205,0.0925000)(0.206,0.0910000)(0.207,0.0895000)
(0.208,0.0880000)(0.209,0.0865000)(0.210,0.0850000)(0.211,0.0835000)(0.212,0.0820000)(0.213,0.0805000)(0.214,0.0790000)(0.215,0.0775000)
(0.216,0.0760000)(0.217,0.0745000)(0.218,0.0730000)(0.219,0.0720000)(0.220,0.0711111)(0.221,0.0702222)(0.222,0.0693333)(0.223,0.0684444)
(0.224,0.0675556)(0.225,0.0666667)(0.226,0.0657778)(0.227,0.0648889)(0.228,0.0640000)(0.229,0.0631111)(0.230,0.0622222)(0.231,0.0613333)
(0.232,0.0604444)(0.233,0.0595556)(0.234,0.0586667)(0.235,0.0577778)(0.236,0.0568889)(0.237,0.0560000)(0.238,0.0551111)(0.239,0.0542222)
(0.240,0.0533333)(0.241,0.0524444)(0.242,0.0515556)(0.243,0.0506667)(0.244,0.0497778)(0.245,0.0488889)(0.246,0.0480000)(0.247,0.0471111)
(0.248,0.0462222)(0.249,0.0453333)(0.250,0.0444444)(0.251,0.0435556)(0.252,0.0426667)(0.253,0.0418750)(0.254,0.0412500)(0.255,0.0406250)
(0.256,0.0400000)(0.257,0.0393750)(0.258,0.0387500)(0.259,0.0381250)(0.260,0.0375000)(0.261,0.0368750)(0.262,0.0362500)(0.263,0.0356250)
(0.264,0.0350000)(0.265,0.0343750)(0.266,0.0337500)(0.267,0.0331250)(0.268,0.0325000)(0.269,0.0318750)(0.270,0.0312500)(0.271,0.0306250)
(0.272,0.0300000)(0.273,0.0293750)(0.274,0.0287500)(0.275,0.0281250)(0.276,0.0275200)(0.277,0.0270400)(0.278,0.0265600)(0.279,0.0260800)
(0.280,0.0256000)(0.281,0.0251200)(0.282,0.0246400)(0.283,0.0241600)(0.284,0.0236800)(0.285,0.0232000)(0.286,0.0227200)(0.287,0.0222400)
(0.288,0.0217600)(0.289,0.0212800)(0.290,0.0208000)(0.291,0.0203200)(0.292,0.0198400)(0.293,0.0193889)(0.294,0.0190000)(0.295,0.0186111)
(0.296,0.0182222)(0.297,0.0178333)(0.298,0.0174444)(0.299,0.0170556)(0.300,0.0166667)(0.301,0.0162778)(0.302,0.0158889)(0.303,0.0155000)
(0.304,0.0151111)(0.305,0.0147222)(0.306,0.0143673)(0.307,0.0140408)(0.308,0.0137143)(0.309,0.0133878)(0.310,0.0130612)(0.311,0.0127347)
(0.312,0.0124082)(0.313,0.0120816)(0.314,0.0117551)(0.315,0.0114286)(0.316,0.0111250)(0.317,0.0108437)(0.318,0.0105625)(0.319,0.0102813)
(0.320,0.0100000)(0.321,0.0097187)(0.322,0.0094375)(0.323,0.0091562)(0.324,0.0088889)(0.325,0.0086420)(0.326,0.0083951)(0.327,0.0081481)
(0.328,0.0079012)(0.329,0.0076543)(0.330,0.0074074)(0.331,0.0071800)(0.332,0.0069600)(0.333,0.0067400)(0.334,0.0065200)(0.335,0.0063000)
(0.336,0.0060826)(0.337,0.0058843)(0.338,0.0056860)(0.339,0.0054876)(0.340,0.0052893)(0.341,0.0050972)(0.342,0.0049167)(0.343,0.0047361)
(0.344,0.0045556)(0.345,0.0043787)(0.346,0.0042130)(0.347,0.0040473)(0.348,0.0038817)(0.349,0.0037245)(0.350,0.0035714)(0.351,0.0034184)
(0.352,0.0032711)(0.353,0.0031289)(0.354,0.0029867)(0.355,0.0028516)(0.356,0.0027187)(0.357,0.0025882)(0.358,0.0024637)(0.359,0.0023395)
(0.360,0.0022222)(0.361,0.0021053)(0.362,0.0019945)(0.363,0.0018850)(0.364,0.0017800)(0.365,0.0016780)(0.366,0.0015785)(0.367,0.0014835)
(0.368,0.0013913)(0.369,0.0013021)(0.370,0.0012160)(0.371,0.0011331)(0.372,0.0010535)(0.373,0.0009770)(0.374,0.0009037)(0.375,0.0008333)
(0.376,0.0007659)(0.377,0.0007016)(0.378,0.0006401)(0.379,0.0005818)(0.380,0.0005263)(0.381,0.0004737)(0.382,0.0004240)(0.383,0.0003773)
(0.384,0.0003333)(0.385,0.0002922)(0.386,0.0002539)(0.387,0.0002183)(0.388,0.0001856)(0.389,0.0001555)(0.390,0.0001282)(0.391,0.0001036)
(0.392,0.0000816)(0.393,0.0000623)(0.394,0.0000457)(0.395,0.0000316)(0.396,0.0000202)(0.397,0.0000113)(0.398,0.0000050)(0.399,0.0000013)
(0.400,0.0000000)
}
\begin{scope}[x=12.4cm,y=7.8cm]
\node[anchor=west,font=\sffamily\bfseries\small] at (-.074,.551) {(a) \quad Order setting the minimum cost};
\fill[light] (0,0) rectangle (.5,.5);
\fill[sea!35] (0,0)--(.5,.5)--(.5,0)--cycle;
\fill[sea!80!ink] (0,0)--(.5,{.5*12/19})--(.5,0)--cycle;
\fill[amber!78] (0,0)--(.5,{.5*6/11})--(.5,0)--cycle;
\fill[sky] (0,0)--(.5,.2)--(.5,0)--cycle;
\foreach \a in {.4,6/11,12/19,1}
 \draw[white,line width=.6pt] (0,0)--(.5,{.5*\a});
\draw[white,opacity=.48] (.4,0)--(.4,.5);
\draw[ink,semithick,dashed] (.4,0)--(.4,.5);
\node[fill=ink,draw=white,circle,inner sep=2.2pt] at (.4,.18) {};
\node[align=center] at (.143,.374) {Subexponential\\$R=0$};
\node[white] at (.299,.065) {$d=1$};
\node[rotate=16.5] at (.303,.143) {$d=2$};
\node[white,rotate=20] at (.459,.270) {$d=3$};
\node[rotate=26] at (.303,.240) {$d\ge4$};
\draw[ink,thin] (0,0) rectangle (.5,.5);
\foreach \x in {0,0.1,0.2,0.3,0.4,0.5}{
 \node[below] at (\x,-.006) {\x};
 \node[left] at (0,\x) {\x};}
\node[rotate=90] at (-.064,.25) {Sensitivity exponent $\lambda$};
\node at (.25,-.078) {Accuracy exponent $\beta$};
\end{scope}
\begin{scope}[xshift=8.95cm,x=15.5cm,y=4.875cm]
\node[anchor=west,font=\sffamily\bfseries\small] at (-.059,.882) {(b) \quad Minimum exponent at $\beta=0.4$};
\foreach \y in {0,0.2,0.4,0.6,0.8}{
 \draw[grid] (0,\y)--(.4,\y);
 \node[left] at (0,\y) {\y};}
\foreach \x in {0,0.1,0.2,0.3,0.4}
 \node[below] at (\x,-.01) {\x};
\fill[white] (.28,.43) rectangle (.397,.8);
\draw (0,.8)--(0,0)--(.4,0);
\foreach \d/\c in {1/sky,2/amber,3/sea,4/ink!45}{
 \draw[\c,line width=1.2pt,dashed] (0,{.8/\d})--({.4*\d/(\d+1)},0);
 \draw[\c,line width=1.2pt,dashed] (.287,{.855-.092*\d})--(.316,{.855-.092*\d});
 \node[anchor=west] at (.319,{.855-.092*\d}) {$d=\d$};}
\draw[ink,line width=1.15pt] plot coordinates {\envelope};
\draw[ink] (.18,.13)--(.208,.335)--(.235,.335);
\node[align=left,anchor=west] at (.236,.335) {$\lambda=0.18$\\$R=0.13$};
\node[fill=ink,draw=white,circle,inner sep=2.2pt] at (.18,.13) {};
\node[rotate=90] at (-.051,.4) {CNOT exponent $R$};
\node at (.2,-.125) {Sensitivity exponent $\lambda$};
\end{scope}
\end{tikzpicture}%%
\caption{\label{fig:accuracy}\textbf{Which order sets the cost at finite accuracy?}
Here $\alpha=1$ and the number of non-Clifford gates at zero is sublinear.
The optimal CNOT exponent is $R=\rate(0)$.
(a) The integer $d$ maximizing Eq.~\eqref{eq:envelope} as the demanded
accuracy exponent $\beta$ and allowed sensitivity exponent $\lambda$ vary.
The boundaries for $0<\beta\le1/2$ are
$\lambda/\beta=d(d+1)/(d^2+3d+1)$ between orders $d$ and $d+1$.
Above the diagonal the exponential rate vanishes.
(b) Along the dashed cut at $\beta=0.4$, the highest of the order-dependent
lower bounds gives the achievable rate. The marked point is set by
order two even though the displacement bound is linear in $|\theta|$.}
\end{figure*}

\subsection{Reading the phase diagram}

With subexponential sensitivity $(\lambda=0)$ the rate reduces
to $\min(1-\sigma,2\beta)/q$. In particular, at zero width
an absolute error of $2^{-m/2}$ already demands the exact
exponent. At fixed positive tolerance the sampled order-$q$
circuit costs at most $O_\alpha(m^2)$ CNOTs. More generally
for $\sigma<1$ and finite $\beta$, the rate is positive
precisely when $\lambda<\alpha\beta$, since $s_d$ decreases
to $1/\alpha$. A zero rate alone guarantees only subexponential
cost.

For example, take linear displacement, a sublinear gate
budget, $\epsilon=2^{-0.4m}$ and $L=2^{0.18m}$.
The first-order test gives an exponent of $0.08$.
For general $d$ the exponent is $0.44/d-0.36/d^2$, which is
largest at $d=2$. Hence the minimum is
$2^{0.13m+o(m)}$ [Fig.~\ref{fig:accuracy}]. Keeping only the first order
would underestimate the exponent by $0.05$.

The choice of error criterion matters. If we additionally
require error at most $\epsilon|\theta|$ near zero, the
optimal exponent is $\min(1-\sigma,2\beta)/q$ even for
exponentially large $L$. To see this, divide the finite-angle
inequality in Appendix~\ref{app:witness} by $|\theta|$ and
send $\theta$ to zero at order $q$. The higher orders vanish.
The order-$q$ upper bound already has error proportional to
$|\theta|$ and can meet both tolerances by a constant adjustment
of $\delta$.

\section{The cost in non-Clifford gates}\label{sec:applications}

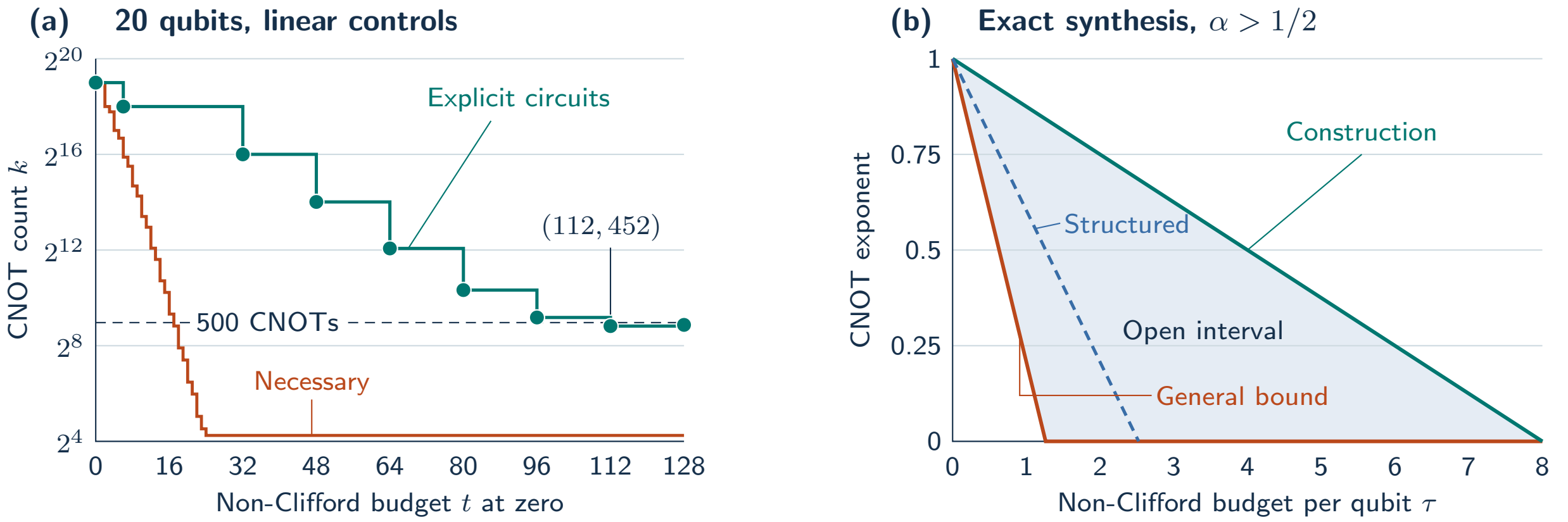
\begin{figure*}[t]
\centering
\begin{tikzpicture}[font=\sffamily\footnotesize,ink]
\def\necessary{(0.00000000,19.00000000)(1.00000000,19.00000000)(1.00000000,19.00000000)(2.00000000,19.00000000)(2.00000000,17.99994496)(3.00000000,17.99994496)(3.00000000,17.77755713)(4.00000000,17.77755713)(4.00000000,16.99994496)(5.00000000,16.99994496)(5.00000000,16.67802237)(6.00000000,16.67802237)(6.00000000,15.88448059)(7.00000000,15.88448059)(7.00000000,15.50354626)(8.00000000,15.50354626)(8.00000000,14.67804989)(9.00000000,14.67804989)(9.00000000,14.25701946)(10.00000000,14.25701946)(10.00000000,13.40301202)(11.00000000,13.40301202)(11.00000000,12.95365083)(12.00000000,12.95365083)(12.00000000,12.07714952)(13.00000000,12.07714952)(13.00000000,11.60733031)(14.00000000,11.60733031)(14.00000000,10.71338651)(15.00000000,10.71338651)(15.00000000,10.22761594)(16.00000000,10.22761594)(16.00000000,9.32192809)(17.00000000,9.32192809)(17.00000000,8.82336724)(18.00000000,8.82336724)(18.00000000,7.90689060)(19.00000000,7.90689060)(19.00000000,7.40087944)(20.00000000,7.40087944)(20.00000000,6.47573343)(21.00000000,6.47573343)(21.00000000,5.97727992)(22.00000000,5.97727992)(22.00000000,5.04439412)(23.00000000,5.04439412)(23.00000000,4.52356196)(24.00000000,4.52356196)(24.00000000,4.24792751)(25.00000000,4.24792751)(25.00000000,4.24792751)(128.00000000,4.24792751)(128.00000000,4.24792751)}
\def\feasible{(0.00000000,19.00000000)(6.00000000,19.00000000)(6.00000000,18.00003302)(32.00000000,18.00003302)(32.00000000,16.00149616)(48.00000000,16.00149616)(48.00000000,14.01157670)(64.00000000,14.01157670)(64.00000000,12.06743436)(80.00000000,12.06743436)(80.00000000,10.32642949)(96.00000000,10.32642949)(96.00000000,9.17990909)(112.00000000,9.17990909)(112.00000000,8.82017896)(128.00000000,8.82017896)(128.00000000,8.82017896)}
\def\candidates{0/19.00000000,6/18.00003302,32/16.00149616,48/14.01157670,64/12.06743436,80/10.32642949,96/9.17990909,112/8.82017896,128/8.87036472}
\def\loweredge{(0.00000000,1.00000000)(1.26185951,0.00000000)(8.00000000,0.00000000)}
\def\upperedge{(0.00000000,1.00000000)(1.26185951,0.84226756)(8.00000000,0.00000000)}
\def\threshold{1.26185951}
\begin{scope}[x=.048cm,y=.25cm]
\node[anchor=west,font=\sffamily\bfseries\small] at (-17,21.5) {(a) \quad 20 qubits, linear controls};
\foreach \y in {4,8,12,16,20}{
 \draw[grid] (0,\y)--(128,\y);
 \node[left] at (0,\y) {$2^{\y}$};}
\foreach \x in {0,16,32,48,64,80,96,112,128}
 \node[below] at (\x,3.8) {\x};
\draw (0,20)--(0,4)--(128,4);
\draw[ink,densely dashed] (0,8.96578)--(128,8.96578);
\draw[amber,line width=.9pt] plot coordinates {\necessary};
\draw[sea,line width=.95pt] plot coordinates {\feasible};
\foreach \x/\y in \candidates
 \node[circle,fill=sea,draw=white,inner sep=1.6pt] at (\x,\y) {};
\node[sea,fill=white,inner sep=1pt] at (92,18.3) {Explicit circuits};
\draw[sea] (86,17.4)--(68,12.07);
\node[amber,fill=white,inner sep=1pt] at (47,6.45) {Necessary};
\draw[amber] (47,5.75)--(47,4.25);
\node[anchor=west,fill=white,inner sep=1pt] at (21,9) {500 CNOTs};
\draw[ink] (112,9.3)--(112,12.1);
\node[fill=white,inner sep=1pt] at (110,12.95) {$(112,452)$};
\node[rotate=90] at (-17,12) {CNOT count $k$};
\node at (64,1.35) {Non-Clifford budget $t$ at zero};
\end{scope}
\begin{scope}[xshift=8.95cm,yshift=1cm,x=.77cm,y=4cm]
\node[anchor=west,font=\sffamily\bfseries\small] at (-1,1.094) {(b) \quad Exact synthesis, $\alpha>1/2$};
\fill[sky!13] (0,1)--(8,0)--(\threshold,0)--cycle;
\foreach \y/\s in {0/0,.25/0.25,.5/0.5,.75/0.75,1/1}{
 \draw[grid] (0,\y)--(8,\y);
 \node[left] at (0,\y) {\s};}
\foreach \x in {0,1,2,3,4,5,6,7,8} \node[below] at (\x,-.013) {\x};
\draw (0,1)--(0,0)--(8,0);
\draw[amber,line width=1.1pt] plot coordinates {\loweredge};
\draw[sea,line width=1.1pt] plot coordinates {\upperedge};
\draw[sky,line width=.95pt,densely dashed] (0,1)--({2*\threshold},0);
\node[sea,fill=white,inner sep=1pt] at (5.55,.81) {Construction};
\draw[sea] (5.55,.75)--(4,.5);
\node[ink] at (3.4,.285) {Open interval};
\draw[amber] (.91,.28)--(.91,.12)--(2.7,.12);
\node[amber,anchor=west,inner sep=1pt] at (2.7,.12) {General bound};
\draw[sky] (1.12,.556)--(1.46,.57);
\node[sky,anchor=west,inner sep=1pt] at (1.46,.57) {Structured};
\node[rotate=90] at (-1.22,.5) {CNOT exponent};
\node at (4,-.165) {Non-Clifford budget per qubit $\tau$};
\end{scope}
\end{tikzpicture}%%
\caption{\label{fig:counts}\textbf{The non-Clifford gates left at zero.}
(a) Exact conditional phase, $m=20$, $\alpha=L=1$.
The upper staircase keeps the cheapest displayed circuit
within each non-Clifford budget $t$. Each dot gives a
circuit's actual count $t_0$ at zero and its CNOT count $k$. The lower staircase combines
Theorem~1 with connectivity for $t\ge2$. For $t=0,1$ the original-basis
corollary is tight, since a single non-Clifford gate surrounded by
Cliffords cannot implement the identity. The dashed line marks a 500-CNOT cap.
(b) Asymptotic bounds for exact synthesis, with
$\tau=\lim_{m\to\infty} t/m$ the budget per qubit.
The shaded interval lies
between the general lower bound and the construction. The dashed
bound applies only to the structured circuits of
Sec.~\ref{sec:geometry}. The curves bound the lower and upper
limits even when the exponent does not converge.}
\end{figure*}

\subsection{A 500-CNOT budget}

Suppose a compiler must implement Eq.~\eqref{eq:target} on
20 qubits with linear settings and at most 500 CNOTs.
Equation~\eqref{eq:sharp} requires at least 640 CNOTs
if $t=16$. At $t=17$ it requires 453, leaving open the
possibility of meeting the cap. A circuit with $t_0=112$
uses 452 CNOTs and $L=1$ [Fig.~\ref{fig:counts}(a)].
Thus the least feasible non-Clifford budget lies between
17 and 112. The circuit with $t_0=128$ uses 468 CNOTs.
Removing two more controls saves 48 CNOTs in the variable
rotations but adds 64 in the fixed computation. A larger
budget need not be spent in full.

\subsection{Which rates are determined?}

Let $\tau=\lim_{m\to\infty}t/m$ be the asymptotic
non-Clifford budget per data qubit. The relation
$b_0\le t_0$ and the construction of
Appendix~\ref{app:budget} give
\begin{align}
 \rate(\min\{\tau,1\})&\le\liminf_m\frac{\log_2\ct}{m}
 \notag\\
 &\le\limsup_m\frac{\log_2\ct}{m}
 \le\rate(\min\{\tau/8,1\}).
 \label{eq:budget}
\end{align}
The construction removes $p=\min\{m,t/8\}+O(1)$ controls
using two reversible tests. The linear circuit of
Fig.~\ref{fig:regimes}(a) spends 496 non-Clifford gates at
zero for its 380 CNOTs on 20 qubits.

The bounds can coincide even at linear budgets. If order $d$
attains $\rate(0)$ and $\tau\le1-d\rate(0)$, the lower bound
in Eq.~\eqref{eq:budget} at that order is unchanged.
In Fig.~\ref{fig:accuracy}(b) the exponent $0.13$ therefore
holds throughout $0\le\tau\le0.74$.

For exact synthesis at $\alpha>1/2$,
$\log_2\meanpow(t)=(t/2)\log_2 3+O(\log(t+1))$.
Theorem~1 therefore sharpens the lower bound to
\begin{equation}
 \liminf_m\frac{\log_2\ct(\alpha,L,0)}m
 \ge [1-\tfrac12\tau\log_2 3]_+ .
 \label{eq:count}
\end{equation}
Even one non-Clifford gate per qubit leaves exponential
CNOT cost. Polynomial cost requires at least
$(2/\log_2 3)m-O(\log m)$ such gates. The construction in Appendix~\ref{app:budget}
suffices at $8m+O(1)$. The optimal coefficient remains
open [Fig.~\ref{fig:counts}(b)].

\subsection{When the arrangement of gates matters}\label{sec:geometry}

A compiler can also inspect how the circuit returns to
identity. A computation followed by its exact reversal,
for example, passes through the same intermediate frames
twice. Counting from the midpoint of the outward path
puts every frame within $\ceil{t_0/4}$ non-Clifford gates.
A related improvement survives arbitrary interleaving of
independently closing computations.

For example, apply non-Clifford rotations on distinct
wires and then their inverses in the same order. The
circuit can be far from identity halfway through, and no
rotation need be adjacent to its inverse. Yet each wire
traces its own closed sequence of length two. The next
result allows each such sequence to have its own reference
point. This is possible even for components whose gates
do not commute internally.

\begin{samepage}
\textbf{Theorem 4 (commuting components).}\enspace
Assume exact synthesis with $\alpha>1/2$. Move Cliffords
at zero to the output, conjugating the intervening gates
as in Appendix~\ref{app:closure}. Suppose the remaining
$T=t_0>0$ gates split into components of sizes $n_i$.
Gates in different components commute, and the ordered
product in each component is Clifford. Let $e$ count
the even sizes. There is a common reference frame from
which every prefix can be reached with at most
$r_{\rm ref}$ non-Clifford gates and arbitrary Cliffords.
This radius satisfies
\begin{align}
 \act(H)&\le(m+k)3^r_{\rm ref},\notag\\
 r_{\rm ref}&\le\frac{T}{4}\left[1+
 \left(\frac{\sum_i n_i^2+8e}{T^2}\right)^{1/3}\right].
 \label{eq:components}
\end{align}
The proof in Appendix~\ref{app:frames} chooses a common
reference that need not occur in the circuit.
\end{samepage}

If $\max_i n_i=o(T)$, then $r_{\rm ref}\le T/4+o(T)$.
For $H_*$, polynomial CNOT count in this class requires
$T\ge(4/\log_2 3)m-o(m)$. Equation~\eqref{eq:commonframe} gives the same leading
bound for a computation followed by its reversal. Conversely, attaining the
general threshold $T=(2/\log_2 3)m+o(m)$ with polynomial
CNOT count would require one component of size $T-o(m)$
in every such partition, since $\sum_i n_i^2\le T\max_i n_i$.
These are necessary structural conditions.

\section{Applications to circuit design}

\subsection{Exact CNOT minima for qubit excitations}

An $n$th-order qubit excitation rotates the two states
$a=0^n1^n$ and $b=1^n0^n$ on $m=2n$ wires. Its generator is
\begin{equation}
 H_{\rm ex}=i(\ket b\bra a-\ket a\bra b).
 \label{eq:exc}
\end{equation}
These operations arise in quantum chemistry
\cite{yordanov,rank,approxex}. Flipping the last $n$ bits and
copying the first bit into all others by CNOTs maps the pair
to $0^m$ and $10^{m-1}$. A local Clifford maps the remaining
$Y$ axis to $Z$. Including the inverse costs $2(m-1)$ extra
CNOTs and leaves the control resources unchanged. Theorems~2
and 3 therefore apply to the excitation itself. The accuracy
here concerns the full unitary, including all unselected states.

\textbf{Corollary (qubit excitations).}\enspace
If every gate is Clifford at zero and each local displacement
is $o(\sqrt{|\theta|})$, the minimum over fixed CNOT
sequences implementing the excitation for all angles,
even with clean ancillas (Sec.~\ref{sec:clean}), is
\begin{equation}
 \boxed{k_{\rm ex}=2^{2n-1}+4n-4.}
 \label{eq:excitation}
\end{equation}
For $n=2$ this proves optimality of the 12-CNOT count
achieved by Shaik~\cite{shaik} within the stated class.
Appendix~\ref{app:excitation} gives an all-order construction
and a matching count. The unrestricted double-excitation
minimum is a separate question.

\subsection{A phase on one state}

Let $\Pi_m=\Pzero{m}$ be the projector onto the all-zero
state. The phase evolution it generates has optimal
exponent $\rate(0)$ for $t=o(m)$ and sufficiently large
$L$. The lower bound follows from $\eff(\Pi_m)=1$.
For the upper bound, let $\Pi_j$ project onto zero on
the first $j$ wires and act as identity on the rest,
with $\Pi_0=I$. Then
\begin{equation}
 \Pi_m=2^{-m}I+\sum_{j=1}^m 2^{j-m-1}\Pi_{j-1}Z_j .
 \label{eq:projector}
\end{equation}
The terms commute, and the scalar is free. Apply the
zero-width circuits to the terms with angles
$c_j\theta$, where $c_j=2^{j-m-1}$, and errors at most
$\epsilon/m$. For $\lambda=0$ use order $q$ throughout.
The displacement is $O_\alpha(|\theta|^\alpha)$ since
$\sum_j c_j^\alpha$ is bounded independently of $m$.
For $\lambda>0$ allocate $L/m$ to each term. Bounding every
stage cost using $m$ qubits in Eq.~\eqref{eq:stagecost}
changes only polynomial factors in the combined cost.
Conjugation by a fixed Clifford extends this result to a
phase on any stabilizer state~\cite{clifford}.

\subsection{What can clean ancillas save?}\label{sec:clean}

Permit any finite number $a$ of ancillary qubits, with
the input embedding $J\ket{\psi}=\ket{\psi}\ket{0^a}$.
Require, for every real angle $\theta$,
\[
 C(\theta)J=e^{i\phi(\theta)}Je^{-i\theta H},
\]
where $\phi(\theta)$ is an input-independent global phase. We count every CNOT and apply
the same control and non-Clifford budgets to all wires.
The circuit may act arbitrarily outside the input subspace.

\textbf{Theorem 5 (exact synthesis with clean ancillas).}\enspace
With Clifford gates at zero and individual displacements
$o(\sqrt{|\theta|})$, the exact minima remain $2^{m-1}$
for Eq.~\eqref{eq:target} and $2^{m-1}+2m-4$ for the
excitation on $m=2n$ wires. More generally, for any
nonscalar $H$ and $t_0\le t$, the same displacement
condition implies
\[
 \act(H)\le m+k\,3^{\floor{t/2}} .
\]
Under Eq.~\eqref{eq:control} with $0<\alpha\le1$, put
$q=\floor{1/\alpha}$ as before. Let $N_{\rm loc}=m+4k$
bound the number of local slots after removing untouched
ancillas and merging local gates. Then
\begin{equation}
 \boxed{\act(H)\le M_\circ(H)\le
  3^t\sum_{j=1}^{\min(q,N_{\rm loc})}\binom{N_{\rm loc}}{j}3^j .}
 \label{eq:clean}
\end{equation}

The first inequality is spectral and holds in every
basis by Theorem~1. For $H_*$ and $H_{\rm ex}$,
$\act=M_\circ=2^{m-1}$. Since
the sum is at most $(1+3N_{\rm loc})^q$,
\[
 1+3(m+4k)\ \ge\ 2^{(m-1-t\log_2 3)/q}.
\]
Thus for fixed $\alpha$, $t=o(m)$ and $L\ge\cutoff$ as
in Theorem~2, the optimal exact CNOT exponent remains
$1/q$. The upper bounds already use no ancillas.
For $\alpha>1$ all local changes are $o(|\theta|)$,
so no finite circuit realizes a nonscalar generator.

Appendix~\ref{app:clean} proves these claims using only
closure on the input subspace. We make no extension of
the cyclic average in Eq.~\eqref{eq:sharp}, the encoded
width bounds or the finite-accuracy theorem to this model.

\section{What can a variational update achieve?}\label{sec:variational}

Consider a differentiable ansatz on $m$ data qubits
with $k$ fixed CNOTs and no ancillas. We now
allow the optimizer to choose \emph{any} parameter
velocities. We ask how much of a desired motion it can
recover, even if it knows the gradient exactly.

\subsection{Following a Hamiltonian}

Let $W$ be the initial unitary. The requested step is
$W e^{-i\theta H}$, with $\theta$ parameterizing an
update path through $C(0)=W$. Write $\dot C$ for the
derivative of $C$ at $\theta=0$ along that path and
$A=(iW^\dagger\dot C)^\circ$ for its traceless Hermitian
velocity in the input frame. Let $\mathcal V$ be the real
space of these velocities as the parameter velocities
vary. For nonscalar $H$, let $\eta$ be the fraction of
squared target velocity recovered by least squares.
\begin{equation}
 \eta=1-\min_{A\in\mathcal V}
 \frac{\|H^\circ-A\|_F^2}{\|H^\circ\|_F^2}.
 \label{eq:capture}
\end{equation}
Equivalently, apply the circuit to one
half of a maximally entangled pair of registers. Removing
the phase component, the squared state velocity error is
$\|H^\circ-A\|_F^2/2^m$. This connects variational
simulation~\cite{yuan} to the Hilbert--Schmidt objective
of quantum compiling~\cite{khatri}. The comparison is
relative because the absolute signal of a two-level
rotation can be small on a large register.

\textbf{Theorem 6 (variational update).}\enspace
At any gatewise Clifford point,
\begin{equation}
 \boxed{\eta\,\act(H)\le m+k.}
 \label{eq:varcliff}
\end{equation}
More generally, merge consecutive local gates on each
wire between incident CNOTs. For each of the resulting
slots, vary that slot alone along its allowed local
directions and record the Pauli labels in its contribution
to $A$. Let $w$ be the largest number of distinct labels
in any one such list. For arbitrary initialization,
\begin{equation}
 \boxed{\eta\,\act(H)\le (m+2k)w.}
 \label{eq:varlist}
\end{equation}
For a shared parameter, each slot contributes one term
to the chain rule. We take the union over the local
directions in that slot's differential, before summing
over slots. The bounds do not require that the ansatz
realize the target at any nonzero angle.

\key{Proof.}
All feasible velocities are supported on the union
$\mathcal S$ of the lists. Orthogonal projection onto
this larger coordinate space gives
\[
 \eta\,\act(H)\le
 \sum_{P\in\mathcal S}\frac{|\tr(PH)|^2}{\nu^2}.
\]
Each summand is at most one by Theorem~1 and there
are at most $m+2k$ slots. At a Clifford point the
endpoint counting argument in the local corollary to
Theorem~1 bounds the weight of the entire union by
$m+k$. This proves both inequalities.

For the conditional phase and the excitation,
$\act=2^{m-1}$ in every basis. In the 20-qubit example
of Sec.~\ref{sec:intro}, the relative residual norm is
therefore at least $\sqrt{1-400/524\,288}>0.9996$.
Rescaling the parameters cannot improve this number.

For scalar $W$ and $t_0\le t$, the same argument gives
\[
 \eta\,\act(H)\le m+k\meanpow(t).
\]
Indeed, conjugating the target and the velocity space
together preserves $\eta$. In each reference frame of
Appendix~\ref{app:frames}, the projection argument thus
requires weight at least $\eta\act(H)$. Averaging gives
the claim. In particular, even to capture a fixed positive
fraction with polynomially many CNOTs requires
$t\ge(2/\log_2 3)m-O(\log m)$ for these two generators.

\subsection{One state and one product observable}

A small Hilbert--Schmidt overlap alone gives no bound
on a particular energy slope. Take input $\ket{0^m}$
and suppose $W\ket{0^m}=\ket{0^m}$ up to phase.
Minimize the expectation $E$ of
\[
 B=X\otimes F^{\otimes(m-1)},\qquad F=(X+Z)/\sqrt2 .
\]
Here $F$ denotes a Hadamard. Each shot uses a single
product basis and the product of the measured signs.
Set $\ket v=B\ket{0^m}=\ket1\ket+^{\otimes(m-1)}$.
Let $\ket d$ be the state derivative at initialization
with the component along $\ket{0^m}$ removed. The energy
derivative there is $\dot E=2\operatorname{Re}\langle v|d\rangle$.
We measure the best descent per unit Fubini--Study
distance, the metric used in quantum natural
gradient descent~\cite{stokes}. Let $\eta_E$ be the
fraction of the unrestricted squared slope attained by
the ansatz.
\begin{equation}
 \eta_E=\sup_{d\ne0}\frac{|\dot E|^2}{4\|d\|^2},
 \qquad
 \boxed{\eta_E\,2^{m-1}\le(m+2k)w.}
 \label{eq:energygain}
\end{equation}
We optimize over nonzero feasible velocities and set
$\eta_E=0$ if there are none. Here each slot list contains the
computational basis labels in its phase-orthogonal
state response. At a gatewise Clifford point $w\le3$,
since each propagated Pauli acts on $\ket{0^m}$ as
one basis vector up to phase.

To prove Eq.~\eqref{eq:energygain}, project $\ket v$
onto the union of the lists. Every nonzero coordinate
of $\ket v$ has squared magnitude $2^{1-m}$.
Cauchy--Schwarz gives the bound. The unrestricted
slope is two, independent of $m$. This example needs
neither a reference register nor correctness on any
other input. Unlike Eq.~\eqref{eq:varcliff}, it uses the
structure of the observable in the chosen basis.

\subsection{Classical cost and matching circuits}

Represent a slot response by its coefficient vector $d$
and its objective by a vector $y$. A classical routine
can store $d$ and evaluate $\operatorname{Re}\langle d,y\rangle$
for fresh objectives. For Eq.~\eqref{eq:capture}, $y$ lists
the Pauli coefficients of $H^\circ$. For the energy
gradient, $y$ lists the off-diagonal entries of the first
column of $B$ and the inner product gives half the slope.
For example, propagating three Pauli axes~\cite{lin}
through a prefix or suffix with $t$ non-Clifford gates
produces at most $3^{t+1}$ terms per slot. With polynomial
$k$ and $t_0=O(\log m)$, each slot gradient thus takes
polynomially many arithmetic operations given the
local derivatives and efficient coefficient access.
Yet $\eta$ for $H_*$ and $\eta_E$ for $B$ are then
exponentially small.

Count reads for one slot and a fresh cost vector.
We allow arbitrary preprocessing of the circuit.
Suppose the routine must handle any vector by reading
individual coordinates, without precomputed sums or
factorizations. Then $w$ reads are necessary and
sufficient in the worst case for an exact slot gradient.
Indeed a generic allowed real linear combination of
the slot directions has support on the full list, since
each cancellation imposes a proper linear constraint.
On the zero vector, skipping any supported coordinate
would leave a change on that coordinate undetected.
Even a randomized routine with relative root-mean-square
error tolerance $\delta\in[0,1)$ needs at least
$(1-\delta^2)w$ expected reads in the worst case. On zero it must return zero almost
surely. On a single-coordinate input with nonzero
answer it therefore incurs full squared error whenever
it misses that coordinate. Sum the required hit
probabilities on the zero input. Thus, for worst-case
expected reads $Q$, the two examples obey
\[
 (m+2k)Q\ge(1-\delta^2)2^{m-1}\eta_{\rm task},
\]
where $\eta_{\rm task}$ is $\eta$ for $H_*$ or $\eta_E$
for $B$. The relative error guarantee requires exact
output on a zero answer. An additive tolerance alone
does not give this query bound.

\key{Tight trade-off.}
For either Eq.~\eqref{eq:target} in the simulation task
or $B$ in the energy task, fix any required fraction
$0<\eta_0\le1$ of squared velocity or squared slope.
With list size at most $w$, $1\le w\le 2^{m-1}$,
the minimum CNOT count has the following scaling, with
constants that may depend on $\eta_0$.
\begin{equation}
 \boxed{\Theta_{\eta_0}\!\left(m+\frac{2^{m-1}}w\right).}
 \label{eq:vartrade}
\end{equation}
The lower bound combines the list bounds with
connectivity. If the component containing the first
wire has $b$ wires, only $2^{b-1}$ target coordinates
are accessible. In the simulation task each term must
contain $Z$ on the first wire. In the energy task only
this component can change the first bit, leaving all
others outside it at zero. Thus $\eta_0\le2^{b-m}$ and
$k\ge b-1$. Appendix~\ref{app:var} gives matching
circuits that reach fraction one and implement finite
steps. For example, on 20 qubits the energy circuit uses
$1\,048\,574$, $1\,042$ or $38$ CNOTs for lists of
$1$, $1\,024$ or $524\,288$ entries, respectively. All
three follow the same state path to the ground energy.

The access assumption matters. For this particular $B$,
apply $e^{i\theta Y}$ to the first wire followed by
controlled Hadamards. Then $E(\theta)=-\sin(2\theta)$.
The derivative is elementary despite a list of $2^{m-1}$
entries. The query bound allows shortcuts using known
structure and says nothing about measurement shots.

\section{Discussion}

On four qubits the conditional phase and double
excitation have identical spectra, yet their exact
minima under Clifford initialization and linear control
are eight and twelve CNOTs, respectively. All the
excitation strings act on every wire, which accounts
for the extra cost (Appendix~\ref{app:excitation}).
Neither minimum changes with clean ancillas.

A compiler can screen gradients at a Clifford point
and insert a fixed computation and its inverse when
compiling the selected update. The initial state stays
the same. The directions available to the optimizer
can change exponentially. Theorem~6 quantifies what
is lost if the original circuit must also take the step.

Accuracy matters near zero. Suppose a variational
algorithm estimates a derivative by dividing a change in
an expectation value by the angle step $h$. For an observable of
norm one, an operator-norm error $\epsilon$ at $h$ can
contribute up to $2\epsilon/|h|$ to the quotient when the
baseline is exact. To guarantee convergence from this
estimate one needs $\epsilon=o(|h|)$.
The improvement from increasing $L$ in Fig.~\ref{fig:accuracy}
relies on absolute tolerance. It disappears at the level
of the exponent under the local relative criterion of
Sec.~\ref{sec:finite}.

These results give no criterion for quantum advantage.
It remains open how closely the spectral bounds can be
attained for other eigenbases and where the optimal
linear gate budget lies in Fig.~\ref{fig:counts}(b).

\section*{Data and code availability}
The circuit generators, spectral and rate calculators,
verification programs and figure data are available on
\href{https://github.com/billymao/quantum-circuit-tradeoffs/tree/v1.1.0}{GitHub (v1.1.0)}.
Software Heritage preserves the exact release~\cite{supp}.
From the repository root, \texttt{python3 reproduce.py}
regenerates the figure data and checks the circuits,
including the energy updates in Appendix~\ref{app:var}.
No experimental data were collected.

\smallskip
\noindent\textit{Acknowledgment.}\enspace
OpenAI's LLMs assisted throughout the development of this project.

\appendix
\section{Why a closed circuit has limited width}\label{app:closure}
Ignore Pauli phases. Labels form a binary vector space with symplectic product
given by commutation~\cite{clifford}. Move the zero-angle Cliffords to the output.
A non-Clifford single-qubit gate taking a Pauli axis to a signed axis is a
Clifford times a rotation about a Pauli axis. Its remaining action is on a
Pauli line. A gate preserving no axis acts on a symplectic plane.
Index residual gates by $j$ in chronological order. With $K$ the
accumulated Clifford and $G_j$ the product of the first $j$ residuals,
the prefix is $K G_j$. Factor the next gate as $K'R$, where $K'$ is
Clifford and $R$ is its residual. The new residual in the input frame
is $K^\dagger R K$. Write $A_j$ for the axis line or plane of the
$j$th residual in this frame, and $\mathcal V_j=\sum_{i=1}^{j}A_i$
for the space spanned so far, with $\mathcal V_0=\{0\}$. The $j$th
residual fixes each Pauli in the symplectic orthogonal $A_j^\perp$. Other Paulis split into at
least two labels differing only by elements of $A_j$. In particular the
first $j$ residuals preserve every label coset of $\mathcal V_j$.

Let $B_j$ be the space of labels $P$ for which
$G_j^\dagger P G_j$ is a single Pauli up to sign, as in
unitary stabilizer nullity~\cite{nullity}. It contains
$\mathcal V_j^\perp$. At step $j$ put $A=A_j$, $a=\dim A$
and $c=\dim(A\cap\mathcal V_{j-1})$. The spaces $B_{j-1}$
and $B_j$ agree on $A^\perp$. Modulo this common
intersection, $B_{j-1}$ has dimension
at least $a-c$. Indeed the pairing of $A$ with $\mathcal V_{j-1}^\perp$ has left
kernel $A\cap \mathcal V_{j-1}$, and $\mathcal V_{j-1}^\perp\subseteq B_{j-1}$.

The new space has dimension at most $c$ modulo the intersection. This is
automatic for $c=a$. For $c=0$ every axis outside $A^\perp$ splits into
distinct cosets of $\mathcal V_{j-1}$. The previous inverse product preserves each coset
and is invertible there, so it cannot merge them. If $a=2,c=1$, an eligible
axis must split into just two labels differing by the common line. At most
one axis can do so. Two columns of a three-dimensional orthogonal matrix
supported on the same pair of rows would force the third column to be a
coordinate axis, contrary to the no-axis hypothesis.
The three nonzero classes modulo $A^\perp$ are precisely the three encoded
axes. Thus at most one dimension survives.

It follows that $\dim B_j-\dim B_{j-1}\le2c-a$. The initial and final residual products
are Clifford, the latter by closure. Summing and using
$\dim \mathcal V_j-\dim \mathcal V_{j-1}=a-c$ gives
$2\dim\mathcal V_{t_0}\le\sum_{j=1}^{t_0}a_j\le2t_0$,
where $a_j=\dim A_j$. Symplectic elimination places a
space of dimension $v$ on at most $v$ qubits by pairing anticommuting generators and completing the
commuting remainder to a basis. One Clifford therefore confines every residual
to at most $t_0$ qubits. Every prefix is a Clifford times such a product,
proving Eq.~\eqref{eq:closure}. If every $a_j=1$, the same argument gives
$b_0\le\lfloor t_0/2\rfloor$.

\section{The finite-angle bound}\label{app:witness}

\subsection{Expansion about a scalar circuit}

Combine one-qubit gates between consecutive CNOTs incident
on the same wire. A swap of two disjoint gates leaves the
propagated generators of both gates unchanged. Thus every
remaining direction was already available at an original
prefix. The triangle inequality and unitary invariance give
the corresponding displacement bound.

Write $U_j$ for the prefix immediately before slot $j$ at
zero. Choose phases of the individual settings to realize
their local distances. In the product $C(0)^\dagger C(\theta)$
the factors, in circuit order, are
\[
 I+U_j^\dagger [V_j(0)^\dagger V_j(\theta)-I]U_j .
\]
This follows by inserting the successive zero-angle prefixes
and their inverses. The sum of absolute Pauli coefficients
of each local difference is at most twice its operator norm,
by Cauchy--Schwarz and Pauli orthogonality. Propagate each
of its four axes intact, including identity. At degree $j$
the total absolute coefficient is at most $(2A)^j/j!$ by
the elementary symmetric sum bound, with $A=A(\theta)$.
Let $E_d$ bound the operator norm of the tail beyond
degree $d$.
\begin{equation}
 E_d=e^{2A}(2A)^{d+1}/(d+1)! .
 \label{eq:tail}
\end{equation}

Conjugate the circuit and $H$ by the Clifford of
Eq.~\eqref{eq:width}. Every monomial is a unitary with a
single Pauli label on the last $m-b$ qubits. Modulo phase
this label depends only on the subset of nonidentity axes
used an odd number of times. Through degree $d$ at most
$h_d$ labels are reached, including identity. Denote this
fixed set by $\mathcal J$.

\subsection{A witness on the missing labels}

Let $\Pi_{\mathcal J}$ retain the components of an
operator with labels in $\mathcal J$, and let $D'=2^{m-b}$
be the dimension of the last $m-b$ qubits. For a test
operator $X_{\rm test}$ and a single Pauli label $P$,
\begin{align}
 \one{\Pi_{\mathcal J}X_{\rm test}}
   &\le\sqrt{|\mathcal J|}\,\one{X_{\rm test}},\label{eq:traceproj}\\
 \|\Pi_{\{P\}}X_{\rm test}\|_F^2
   &\le\one{X_{\rm test}}^2/D'. \label{eq:projection}
\end{align}
For the first, average conjugation by a uniform Pauli $Q$ on
the last qubits with weight $\sum_{P\in\mathcal J}(-1)^{\omega(P,Q)}$.
Here $\omega(P,Q)$ is one for anticommuting Paulis
and zero otherwise. Orthogonality of
characters gives the desired projection and a root mean
square weight $\sqrt{|\mathcal J|}$. For the second, use
$\Pi_{\{P\}}X_{\rm test}
=\tr_{\rm last}[X_{\rm test}(I\otimes P)]\otimes P/D'$.
The symbol $\tr_{\rm last}$ traces out the last
$m-b$ qubits. Partial trace contracts the trace norm by duality, and the
Frobenius norm is no larger than the trace norm.

For exact synthesis take $d=q$. By Eq.~\eqref{eq:tail} the
tail is $o(|\theta|)$. Project the circuit onto the missing
labels, divide by $|\theta|$ and take the limit at fixed $m$.
The unknown phase disappears on taking norms, and the
constant term projects to zero. Hence $\Pi_{\mathcal J} H=H$.
Since $\mathcal J$ contains identity, this holds also for $H-aI$
with any real $a$. Summing Eq.~\eqref{eq:projection} for
that shift and minimizing the effective rank gives
Eq.~\eqref{eq:rankbound}.

For positive tolerance use the observable
$B=(H-\Pi_{\mathcal J}H)/\one H$. Its trace norm is at most
$1+\sqrt{|\mathcal J|}$. It annihilates all short products. Each
remaining monomial either gives zero or pairs with
$H/\one H$ with magnitude at most one. For the target use
the absolute value of the trace against $B$, which removes
any phase. This is at least the absolute imaginary part in
the target frame. For $|\theta|\le1$,
\begin{align*}
 |\tr(H\sin(\theta H))|&\ge|\theta|\|H\|_F^2/2,\\
 |\tr((\Pi_{\mathcal J}H)\sin(\theta H))|&\le
 |\mathcal J|\,|\theta|\,\one H^2/D'.
\end{align*}
The first inequality holds eigenvalue by eigenvalue. The
second follows by applying Eq.~\eqref{eq:projection} on each
label to both factors and using
$\one{\sin(\theta H)}\le|\theta|\one H$.
Trace duality therefore gives
\begin{equation}
 s|\theta|\left(\frac12-\frac{h_d\eff}{D'}\right)
 \le E_d+(1+\sqrt{h_d})\epsilon .
 \label{eq:witness}
\end{equation}
At $\theta=x_d$ the allowed displacement is
$A_{\max}=Lx_d^\alpha$. Then $A_{\max}\le s/64$
and $A_{\max}^{d+1}=x_d(s/64)^{d+1}$. In particular
$E_d\le sx_d/8$. If $h_d<D'/(4\eff)$ the left side of
Eq.~\eqref{eq:witness} is at least $sx_d/4$. Thus
$2\sqrt{h_d}\epsilon\ge sx_d/8$, proving Eq.~\eqref{eq:finite}.

\section{Counting in a common reference frame}\label{app:frames}

\key{First-order count.}
Let $U_a$ denote the prefix at any cut $a$ of the circuit
at zero, including both endpoints. Choose a fixed unitary
$V$ and express the target as $H_V=VHV^\dagger$. At cut
$a$ mark every nonidentity Pauli label in the operators
\[
 V U_a^\dagger P U_a V^\dagger,
 \qquad P\mbox{ a one-site Pauli}.
\]
Their union contains the support of $H_V^\circ$. Indeed
the product expansion of Appendix~\ref{app:witness} has
tail $o(|\theta|)$ after degree one under the assumptions
of Theorem~1. Each unmarked coefficient must vanish on
dividing by $|\theta|$ and passing to the limit. The union
therefore has weight at least $\act(H)$ with the weights of
Sec.~\ref{sec:lower} computed for $H_V$.

Suppose $VU_a^\dagger$ can be expressed using Cliffords
and $d_a$ non-Clifford single-qubit gates. Each such gate
maps Pauli labels into a union of three Clifford permutations.
Indeed the three cyclic permutations of the local axes
cover every possible output and fix identity. This cover
works simultaneously on all labels. A pairwise
anticommuting set thus has propagated support of weight
at most $3^{d_a}$.

A local gate changes only the basis of its local span,
leaving the marked support at the cut unchanged. Across a
CNOT the labels that change before propagation, expressed
in the input frame of that CNOT, form the two sets
\[
 \{XI,YI,ZZ,ZY\},\qquad \{IZ,IY,XX,YX\}.
\]
In these two-wire labels the control comes first and
$I$ denotes an identity factor. Each set is pairwise
anticommuting. After propagation, their joint support
covers the symmetric difference of the marked supports.
Let $d_e$ be the propagation budget $d_a$ just before
the $e$th CNOT, for $1\le e\le k$, and let $d_0$ be
the budget at the starting cut. The weight that changes
at CNOT $e$ is at most $2\cdot3^{d_e}$, and the initial
$m$ triples have weight at most $m3^{d_0}$.
Since the first and last supports coincide, every new
label enters and leaves at least once. It follows that
\begin{equation}
 \act(H)\le m3^{d_0}+\sum_{e=1}^k 3^{d_e}.
 \label{eq:commonframe}
\end{equation}

Take $T=t_0>0$ and choose $V=U_c$ at a cut $c$ of the
circuit. Starting the count at $c$ gives initial weight
at most $m$. Closure allows propagation along the shorter
arc in non-Clifford count. Average over one cut in each
of the $T$ cyclic gaps between non-Clifford gates. For each
CNOT the average factor is exactly $\meanpow(T)$ in
Eq.~\eqref{eq:growth}. For $T=0$ every factor is one. For each integer $j$
with positive argument, the geometric series gives
\[
 \meanpow(2j)=\frac{2\cdot3^j-2}{2j},\qquad
 \meanpow(2j+1)=\frac{3^{j+1}-2}{2j+1}
\]
for positive arguments. These values are nondecreasing,
proving Eq.~\eqref{eq:sharp}.

\key{Proof of the original-basis corollary.}
Ignore Pauli signs. In the input frame let
$\mathcal D$ be the diagonal Pauli group and $\mathcal T$
the coset of diagonal labels containing $Z_1$.
\[
 \mathcal D=\langle Z_1,\ldots,Z_m\rangle,\qquad
 \mathcal T=Z_1\langle Z_2,\ldots,Z_m\rangle .
\]
The $M=2^{m-1}$ labels of $\mathcal T$ are precisely the
support of $H_*$. The brackets $\langle\cdot\rangle$ here
denote the subgroup generated by the listed Paulis.
Call a label $Q$ local at cut $a$ if
$U_a Q U_a^\dagger$ acts on one wire. By the first-order
argument above with $V=I$, each required label must be
local at some cut. Of these, only $Z_1$ is local at either endpoint
because the circuit closes at zero. The other $M-1$ labels
must each enter and leave. Since they commute, the two
anticommuting sets above permit at most two such changes
per CNOT.

Count only changes of these $M-1$ labels. At the first
CNOT none can leave, and at most one can enter. Indeed,
local Cliffords have carried $\mathcal D$ to a product of
one axis per wire. Only the product of the two axes on
the CNOT wires can become newly local. Hence
\[
 2(M-1)\le 1+2(k-1),
\]
which gives $k\ge M$ by integrality.

\key{Structure of a saturated walk.}
There is also a parity obstruction. Count all of $\mathcal T$,
including $Z_1$. A circuit with $k=M-1$ would need two
changes at every CNOT. Initially there is one local
generator per wire, exactly one required. Local Cliffords
preserve this property. Assume it holds before a CNOT,
with axes $A,B$ on the control and target. Only $AB$
can enter and at most one required axis can leave.
Saturation forces both changes.

The only two-site Paulis made local by a CNOT are
$XX,YX,ZZ,ZY$, in control-first order. In the first two
cases the target $X$ survives and the product becomes
local on the control. In the last two the control $Z$
survives and the product becomes local on the target.
Thus the product replaces the exiting required axis on
its wire. This proves the induction and leaves the
nonrequired generators unchanged as input labels
$Z_2,\ldots,Z_m$.

Consequently the unique local required label has the form
$Z_1\prod_{i=2}^m Z_i^{s_i}$, where $s_i\in\{0,1\}$ marks
whether the $i$th factor is present. Every CNOT toggles
one bit of the mask $s=(s_2,\ldots,s_m)$. The mask starts and ends at zero. Its walk
has even length, contradicting $k=M-1$ for $m\ge2$.

\key{Proof of the component bound.}
Push the zero-angle Cliffords to the output as in
Appendix~\ref{app:closure}. Each remaining gate is a
Clifford conjugate of one single-qubit gate. Under the
hypotheses of Sec.~\ref{sec:geometry}, record the number of
steps completed in component $i$ modulo its length $n_i$.
After $j$ residual gates, let $x(j)$ record these positions
on the product of cycles. The positions form a closed walk
of length $T$. For positions $x,z$ let $d(x,z)$ be the sum
of cyclic distances across components. Choose $V$ as the
product of the component prefixes indexed by the
coordinates $z_i$ of a reference position $z$. Components commute, and completing a cycle in one
component costs only a Clifford. Thus $VU_a^\dagger$ uses
at most $d(x(j),z)$ non-Clifford gates up to Cliffords,
where $j$ is the number of steps before cut $a$.
Equation~\eqref{eq:commonframe} gives the claim for
$r_{\rm ref}=\min_z\max_j d(x(j),z)$, even when $z$ is never visited.

To bound $r_{\rm ref}$, draw $z$ uniformly. For fixed $j$, the
distance $D_j=d(x(j),z)$ is a sum of independent variables. For
even $n_i$ the individual distance is symmetric about
$n_i/4$ with variance $n_i^2/48+1/6$ by summation.
For odd $n_i$, round a uniform variable on $[0,n_i/2]$
to the nearest integer to obtain the distance. On the first
half interval this decreases the value and on all other
intervals it replaces the variable by its conditional mean.
Consequently replacing this distance by the unrounded
variable can only increase the expectation of an increasing
convex function of the sum. The new variable is symmetric
about $n_i/4$ with variance $n_i^2/48$.

Apply these replacements to $[D_j-T/4]_+^2$ and use
symmetry to take half the resulting variance. For some
common $z$, with $e$ even components,
\[
 \sum_{j=0}^{T-1}[D_j-T/4]_+^2
 \le \frac{T}{96}\left(\sum_i n_i^2+8e\right).
\]
If the largest excess $a=\max_j(D_j-T/4)$ is positive,
then $a\le T/4$. The
distance changes by at most one per step, so the sum is
at least $a^2+2\sum_{j\ge1}[a-j]_+^2\ge 2a^3/3$.
The last inequality follows by trapezoidal integration
of the convex function $[a-x]_+^2$. Combining the bounds
proves Eq.~\eqref{eq:components}. The supplied code also
minimizes the radius directly on all component orderings
through $T=10$ up to relabeling, with $n_i\ge2$.

\section{Exact angles and displacement}\label{app:tree}
Reduce the root angle modulo $2\pi$ to
$[-\pi,\pi]$. At order one with $\alpha=1$ and exact synthesis,
one can use the original angle. Allow empty groups, with an unconditional rotation as a leaf.
At a node with $j>1$ groups, split the groups into two
branches of sizes $l=\lfloor j/2\rfloor$ and $j-l$.
For the desired exponent $y$ at that node, put
$x=|\sin(y/2)|$. Choose the child exponents $u,v$ by
\begin{align*}
 u&=\sgn(y)\arcsin(x^{l/j}),&
 v&=\arcsin(x^{(j-l)/j}).
\end{align*}
Use Cliffords to change the child axes to $X,Y$. For $A=e^{-iuX}$, $B=e^{-ivY}$,
direct multiplication gives
\[
 ABA^\dagger B^\dagger=\cos y\,I-2i\sin(y/2)\,w\cdot(X,Y,Z),
\]
where $w=(\cos u\sin v,-\sin u\cos v,\cos u\cos v)$ is a
real vector of Euclidean length $|w|=\cos(y/2)$. When
$w\ne0$, let $a=w/|w|$ be the unit axis with $Z$ component
$a_z$, and set $P_a=a\cdot(X,Y,Z)$. The alignment gate
$W=(I+ZP_a)/\sqrt{2(1+a_z)}$ satisfies $WP_aW^\dagger=Z$. At $|y|=\pi$ the commutator
is $-I$ and $W=I$ suffices. This proves Fig.~\ref{fig:comm} recursively.

Near $|y|=\pi$, rounding $x$ to one loses the distance
to the endpoint. For a child power $h\in\{l/j,(j-l)/j\}$, compute the
unsigned child angle as $\arccos\sqrt{1-x^{2h}}$, evaluating
$1-x^{2h}$ with \texttt{expm1} and \texttt{log1p} from
$x^2=1-\cos^2(y/2)$ to avoid cancellation.

For $|\theta|\le1$, a descendant with $l'$ leaves in
the order-$d$ tree has exponent of magnitude at most
$(\pi/2)|\theta|^{l'/d}$, using $|\sin(u/2)|\le|\sin u|$
for child angles.
Also $\op{W-I}\le |u|+|v|$ since $a_z\ge\cos u\cos v$. A leaf occurs at
most $2^{\lceil\log_2 d\rceil}$ times. The expanded word has at most $2d^2$
leaves and fewer internal nodes. Including both half-angle copies, for $d\ge2$
the displacement is at most $C_d\min\{1,|\theta|^{1/d}\}$ with $C_d=64d^2$.
For $d=1$ the corresponding bound is the absolute reduced
angle. Since $1/q\ge\alpha$ and reduction does not increase
the absolute angle, these bounds give the stated $\cutoff$.
Each leaf uses at most $2^{\ceil{r/d}}$ CNOTs. If a
half-angle circuit is needed, reduce $\theta$ before halving,
so the full operation remains periodic.

\section{Uniform accuracy on one circuit}\label{app:accuracy}
\key{Error of a single stage.}Use all $r$ controls and the
same list of masks at each leaf in Eq.~\eqref{eq:bias}. With independent
uniform masks, Hoeffding's inequality and a union bound give failure probability
at most $2^{r+1}e^{-S\delta^2/2}$. Thus $S=\lceil2(r+2)\ln(2)/\delta^2\rceil$
suffices for existence. Choose a successful list when compiling. An exhaustive
check of the list may take exponential classical time.
For each mask,
toggle the corresponding parity into the target, apply $e^{-iyZ/S}$ and
reverse the toggles. This gives $e^{-iyf(z)Z}$ with at most $2rS$ CNOTs
and displacement at most $|y|$. The selected block is still exact.

On every other block each leaf has distance at most $\delta|y|$ from identity.
At the parent, let $A,B$ be the two implemented child
unitaries and $u,v$ their intended exponents from
Appendix~\ref{app:tree}. Expanding $AB-BA$ about identity gives
\[
 \op{ABA^\dagger B^\dagger-I}\le2\op{A-I}\op{B-I},
\]
\[
 |uv|\le(\pi/2)^2|\sin(y/2)|\le\pi^2|y|/8 .
\]
By induction the operator error, including both half-angle copies, is at most
$(\pi^2/4)^{d-1}\delta^d|\theta|$. We used the fact that the controls label
orthogonal blocks, so their errors combine by taking the maximum.

\key{Allocating the accuracy.}
Take $L\ge C_q$ for $q\ge2$ or $L\ge\pi^{1-\alpha}$ for $q=1$. Fix a maximum
order $d_{\max}\ge q$. Start with $q$. Install orders $q<j\le d_{\max}$ with $C_j\le L$,
using $z_j=(C_j/L)^{s_{j-1}}$ as the minimum absolute
angle for the order-$j$ stage. They are increasing, since $C_j$
increases and $s_{j-1}$ decreases. Use the highest installed order whose
threshold is reached by the absolute reduced angle. All other stages receive
zero. This obeys Eq.~\eqref{eq:control} for every real angle, including those
above one. The local settings can jump at the thresholds.

For $d<d_{\max}$ the upper endpoint $v$ of an active interval is at most
$\pi\min(1,(C_{d+1}/L)^{s_d})$. Use exact leaves or set
$\delta=\min\{1,(\epsilon/((\pi^2/4)^{d-1}v))^{1/d}\}$ at positive error.
If the requested tolerance already exceeds $v$, simply use
identity on the stage. Otherwise choose the cheaper of the
two circuits to obtain Eq.~\eqref{eq:stagecost}. Since $r=m-1-\max(0,b-1)$,
$r/m\to1-\sigma$. Also $\limsup m^{-1}\log_2 v\le-s_d\lambda$
for an installed stage with $d<d_{\max}$. Hence its upper exponent is at most the $d$th term
of Eq.~\eqref{eq:envelope}. Use exact leaves for order $d_{\max}$ if installed, at rate
at most $1/d_{\max}$. Adding the shared $O(p)$ cost and summing over installed
stages before taking $d_{\max}\to\infty$ proves
the upper rate.

\section{A linear circuit for the fixed operation}\label{app:fixed}
For the linear curve in Fig.~\ref{fig:regimes}(a), flip the chosen controls so success means all ones. For $p\le3$ use a Gray walk of exponent $\pi/2$ conjugated by Hadamards. For $p\ge4$ let $x_i$ be the $i$th flipped control bit.
Start with AND predicates $f=x_1x_2$ and $g=x_3x_4$.
There are $j=\lfloor(p-4)/2\rfloor$ further pairs $(a,b)$
of control bits. For each pair, update the predicates
as follows, with $\oplus$ denoting XOR.
\[
 f\ \longleftarrow\ a(1\oplus b\oplus f),\qquad
 g\ \longleftarrow\ b(1\oplus a\oplus g).
\]
Their product is the old product times $ab$. Compute them in separate blocks
with an $X$ and a relative-phase Toffoli per update~\cite{maslov}. Each predicate
remains the AND of two wires. For example, for the first predicate flip $b$, XOR the old
$f$ into $b$, and use $(a,b)$ as the next pair. For the other
predicate interchange $a$ and $b$. Use Eq.~\eqref{eq:outer} internally with a
relative flip on $f$ and a $Z$ exponent $\pi/4$ on $g$ and any unpaired bit.
Reverse each computation before leaving its block. The diagonal phases cancel
in conjugating $Z$. Hadamards turn the resulting $-iZ$ into $-iX$.
For $p\ge4$ the final phase test includes the two bits
defining $g$ and any unpaired bit, for $r''=p-2-2j$
controls. One application of $F$ uses $6+24j+2^{r''+1}$ CNOTs and at most
$8+32j+2^{r''+1}\le16p$ non-Clifford gates.

More explicitly, a relative Toffoli on controls $a,b$ can be
implemented in time order by
\[
 H_0,\ T_0,\ C_{b0},\ T_0^\dagger,\ C_{a0},\
 T_0,\ C_{b0},\ T_0^\dagger,\ H_0 ,
\]
where wire $0$ is the target, $H_0$ is its Hadamard,
$T_0=e^{-i\pi Z_0/8}$ is its $T$ gate up to phase and
$C_{ij}$ is a CNOT from control $i$ to target $j$. For $m=20$ the fixed
operation has $p=19$, $j=7$ and $r''=3$. Two uses give
$2(6+168+16)=380$ CNOTs.

\section{From a gate budget to a circuit}\label{app:budget}

\key{Two reversible tests.}For the upper bound in Eq.~\eqref{eq:budget}
choose an even number $p=2+2j\le m-3$ of removed
controls, with $j\ge0$ the number of added pairs. Leave
$r'=m-1-p$ controls for the variable block. The two
reversible tests use $p+2$ of the original controls,
leaving $r'-2$ untouched. Begin with two disjoint pairs, with
zero indicators $g_0$ and $f_0$. For each of $j$ new pairs $(a_i,b_i)$,
define two reversible computations $D$ and $E$ on the same input word $x$.
In $D$ change $a_i$ by XOR with the OR of the preceding pair in $D$.
In $E$ change $b_i$ by XOR with the OR of the preceding pair in $E$.
Use the respective initial pairs at level one. The new zero indicators are
\[
 g_i=[a_i=1-g_{i-1}][b_i=0],
\]
\[
 f_i=[a_i=0][b_i=1-f_{i-1}].
\]
For $j\ge1$, at $i=1$ the first computation leaves $b_1$
unchanged, so $g_1=1$ forces $b_1=0$. The second leaves
$a_1$ unchanged, so $f_1=1$ forces $a_1=0$. With these
values the two updated bits equal $1-g_0$ and $1-f_0$.
The same reasoning applies at every level.
Both tests succeed exactly when $a_i=b_i=0$ and both preceding tests
succeed. Thus $g_j f_j$ selects just the zero word on $p+2$ bits.

\key{Changing coordinates.}
View the physical input as $y=D(x)$. This costs no gates as $D$ permutes the words and fixes zero. The test $g_j$ is now a direct check
of two bits. Indeed, writing $P$ for the $p+2$ selected
positions, let $x_P,y_P$ denote the corresponding
subwords. Then
\[
 [y_P=0]=[x_P=0]=g_j(x)f_j(x).
\]
In operator notation $D$ and $E$ implement the respective
bit permutations, allowing relative phases. Define the
change of frame $W=ED^\dagger$. It maps the basis word
$y=D(x)$ to $E(x)$ up to phase, and $W^\dagger$
restores $y$ up to phase.
Use the final pair of $D$ and the untouched bits as the $r'$ controls of $G$
in Eq.~\eqref{eq:outer}. For $F$, apply $W$, flip the target on
the final zero pair of $E$, and undo $W$. This tests $f_j$ and restores the
flags. Relative phases are harmless since $F$ conjugates a diagonal
rotation. For approximate $G$ compare each copy with its ideal version by
the triangle inequality. The error is at most twice the single-copy error.
All fixed operations cancel at zero and add no displacement.

\key{Two rotations in one single-qubit gate.}
Let $\Pi_{00}$ project the preceding pair of wires
$(s,t)$ onto zero, and let $l$ be the wire updated at
the current level. The update is
$\exp[-i(\pi/2)X_l(I-\Pi_{00})]$ up to phases.
Expand it into four commuting rotations $\exp(-i\varphi P)$.
The bits $u,v\in\{0,1\}$ select $Z$ factors and index the
exponent $\varphi$, with entries numbered from zero.
\[
 P=X_l Z_s^u Z_t^v,\qquad
 \varphi=(3,-1,-1,-1)_{u+2v}\,\pi/8 .
\]
The coefficients follow from
$4(I-\Pi_{00})=3I-Z_s-Z_t-Z_sZ_t$.
Write $D_i^a$ for rotation $a$ of update $i$ with the
exponent negated in $D^\dagger$, and $E_i^a$ for the
corresponding forward rotation in $E$. For $j\ge1$ use the
following chronological schedule. Parentheses group rotations in one gate.
\begin{center}\small\setlength{\tabcolsep}{3pt}
\begin{tabular}{@{}ll@{}}
\toprule
Position & Time order\\\midrule
Start & $D_j^3,\ E_j^0$\\
$i=j-1,\ldots,1$ & $(D_{i+1}^1,D_i^3),\ (D_{i+1}^2,E_i^0)$\\
Middle & $D_1^1,\ D_1^2,\ E_1^1,\ E_1^2$\\
$i=1,\ldots,j-1$ & $(D_i^0,E_{i+1}^1),\ (E_i^3,E_{i+1}^2)$\\
End & $D_j^0,\ E_j^3$\\\bottomrule
\end{tabular}
\end{center}
Only adjacent levels can fail to commute. A rotation at level $i+1$
that uses $Z_l$ must precede all four lower rotations targeting $l$ if
it belongs to $D^\dagger$, and follow them if it belongs to $E$.
The schedule respects precisely these constraints.

In a paired slot let $l,h$ be the target wires of the
lower and higher updates, respectively. Their axes are
$X_l$ or $X_lZ_sZ_t$ for the lower update and $Z_lX_h$
for the higher one. A Clifford $C$ sends $X_l,Z_l$ to
the respective axes under $C(\cdot)C^\dagger$.
In time order apply a CNOT from $h$ to $l$, controlled-$Z$ gates
from $l$ to $s,t$ if needed, and a Hadamard on $h$. Between $C^\dagger$
and $C$ use the ordered product of the two local rotations as one
single-qubit gate. Single rotations use just the required controlled-$Z$
gates and their inverses around a local $X$ rotation.

For each adjacent pair of levels, two paired slots use
the lower axis $X_l$ and two use $X_lZ_sZ_t$. Counting
both $C$ and $C^\dagger$ gives $2(2)+2(6)=16$ CNOTs.
Among the eight singles, two have empty masks, four
have one bit and two have two bits. They cost
$2(0)+4(2)+2(4)=16$ CNOTs in total. Thus one $W$ costs
$4(j-1)+8=4j+4$ non-Clifford gates and $16j$ CNOTs. With four copies of $W$ or its inverse and
two relative flips~\cite{maslov}, separate compilation gives $8p+8$ gates
at zero and $64j+6$ CNOTs for $j\ge1$. Let $k_{\rm fixed}$
count both fixed blocks in Eq.~\eqref{eq:outer}. Joint
compilation below gives
\[
 (t_0,k_{\rm fixed})=
 \begin{cases}
 (8p,64j+4) & j\ge1,\\
 (6,6) & j=0 .
 \end{cases}
\]
Choose the largest feasible $p$, or zero if none fits. Then
$p=\min\{m,t/8\}+O(1)$. Apply Appendix~\ref{app:accuracy} to the $r'$
remaining controls. Since $r'/m\to[1-\tau/8]_+$, this
proves the upper bound.

\key{Combining the last rotations with the flip.}
For $j\ge1$, let $a=a_j$ and $b=b_j$ be the final control
pair. In the following gate sequence, abbreviate the
last two rotations of $W$ as $D_{\rm last}=D_j^0$ and
$E_{\rm last}=E_j^3$. For a subset $S\subseteq\{a,b\}$,
let $Q_S=\exp[-i(\pi/8)X_0\prod_{l\in S}Z_l]$, with wire
$0$ the target. The four $Q_S$ give the flip on zero controls. Reorder commuting rotations to obtain
\[
 Q_\varnothing,\quad(E_{\rm last},Q_b),\quad(D_{\rm last},Q_{ab}),\quad
 (Q_a,D_{\rm last}^\dagger),\quad E_{\rm last}^\dagger .
\]
We suppress braces on mask indices. Conjugate by $H_0$ and the two controlled-$Z$ gates removing the masks of
$E_{\rm last}$. For the three pairs toggle $0$ into $b$, then $0,b$ into $a$, then
$0$ into $a$, undoing each parity after one local gate. Two adjacent
toggles cancel. This costs ten CNOTs and five non-Clifford gates.
For comparison, compiling $D_{\rm last},E_{\rm last}$ and their inverses
separately costs eight CNOTs and four non-Clifford gates.
The relative flip adds three and four, respectively.
The joint implementation thus saves one CNOT and three
non-Clifford gates per $F$ before the next step.

\key{Absorbing a rotation.}Commute $R=Q_\varnothing$ to the end of $F=RF'$.
Use $F'$ and replace the inner $G^\dagger$ by $R^\dagger G^\dagger R$.
For $j=0$ take $R=Q_\varnothing^\dagger$ from the last phase inside the
final Hadamard of the three-CNOT relative flip~\cite{maslov}. Removing one rotation from each of $F$ and $F^\dagger$
saves two more non-Clifford gates. For $j\ge1$ this gives
$(8p+8)-2(3+1)=8p$ non-Clifford gates and $(64j+6)-2=64j+4$ CNOTs.
For $j=0$ the two relative flips alone give $8-2=6$
non-Clifford gates and six CNOTs. To see why the modified
middle circuit costs no extra gates at zero, push the basis change down the commutator tree.
Conjugate each alignment gate, which is identity at zero, and pass the
frame times the corresponding Clifford to each child. Each leaf axis is
now signed $X$ or in the $YZ$ plane. Use controlled-$Z$ or controlled-$X$,
respectively, to reverse its sign in the closed parity walk. Both cost one
CNOT. Conjugation preserves displacement and adds no gate at zero.

For $m=20$ and $p=14$ we have $j=6$ and $r'=5$.
The fixed blocks cost $64j+4=388$ CNOTs. Two copies of the
five-control Gray walk add 64 CNOTs, giving the quoted 452.
Here $8p=112$.

\section{An exact count for qubit excitations}\label{app:excitation}
\key{Lower bound for Eq.~\eqref{eq:excitation}.}Assume Clifford gates
at zero and displacements $o(\sqrt{|\theta|})$. Expanding $\ket1\bra0=(X-iY)/2$ gives $M=2^{m-1}$ full-weight
strings of $X$ and $Y$ with an odd number of $Y$'s. They commute pairwise.
At first order each must become local somewhere along the zero-angle
circuit. Indeed, products of two or more gate differences are $o(|\theta|)$
and a single difference is a conjugated local operator. At a CNOT, with
control first, the only labels that can enter or leave the local set are
$\{XI,YI,ZZ,ZY\}$ and $\{IZ,IY,XX,YX\}$. Within each set every pair
anticommutes. Thus at most two target labels change membership. Each must
enter and leave. Since a CNOT can reduce the weight by at most one, the
earliest possible entry is at CNOT $m-1$ and the latest
exit at $k-m+2$, counting from one. Since entries are required,
$2M\le2(k-2m+4)$.

\key{Construction.}We extend the four-qubit circuit in
Fig.~5 of Ref.~\cite{shaik}. Write $R_P(x)=e^{-ixP/2}$
for rotation angle $x$ about Pauli $P$, $R_\pm=R_X(\pm\pi/2)$
and $S=\operatorname{diag}(1,i)$ for the phase gate. A wire
subscript locates a single-qubit gate. The CNOT $C_{ij}$
acts from control $i$ to target $j$. Lists give chronological
order. For $n\ge2$ flip wires
$2,\ldots,n-1$ (wire 0 is leftmost). Apply
$A=(C_{02},C_{13},(C_{0j})_{j=4}^{m-1})$. Both marked inputs now have
all-one flags on wires $2,\ldots,m-1$. Apply $S_2^\dagger$ followed by
$B=(H_0,C_{01},R_{-,0},R_{-,1})$, where $H_0$ is a Hadamard.

Visit the reflected Gray masks $p=i\oplus\lfloor i/2\rfloor$,
where $i$ runs from $0$ to $2^{m-2}-1$ in binary,
with wires $3,\ldots,m-1,2$ in increasing significance.
At each mask, with $|p|$ its Hamming weight, apply $R_Z$ angles $\pm(-1)^{|p|}\theta/2^{m-2}$ to targets
0 and 1 respectively. At each change toggle both targets from the changed
flag. Omit the closing toggle. Apply
$E=(R_{Z,0}(-\pi/2),H_0,C_{01},R_{+,0},R_{+,1})$, undo $A$, apply
$R_{Z,2}(\pi/2)$ and undo the initial flips.

For flag word $z$ the Walsh sum $\sum_p(-1)^{|p|+p\cdot z}$ selects precisely
the all-one word. Here $z_2$ is the flag bit on wire 2.
The missing toggle leaves $(X_0X_1)^{z_2}$. For a
binary exponent $u\in\{0,1\}$,
\begin{align}
 E(X_0X_1)^uB&=i^u e^{i(-1)^u\pi Z_0/4},\\
 B^\dagger(Z_0-Z_1)B&=Y_0X_1+X_0Y_1.
\end{align}
At $u=z_2$, $S_2^\dagger$ cancels $i^u$ and the remaining phase becomes
$e^{i\pi Z_2/4}$ through $A^\dagger$, canceling the last rotation. The
generator on selected flags is $(Y_0X_1+X_0Y_1)/2$, coupling only $00,11$.
The count is $2(m-2)+2+2(2^{m-2}-1)$. For $n=1$ apply $H_0,S_0,R_{+,1}$,
then $C_{01},R_{X,0}(\theta),R_{Z,1}(-\theta),C_{01}$ and undo the first three gates.

The verifier~\cite{supp} also checks every input column through
$n=5$ symbolically using Laurent polynomials.

\section{Exact return of clean ancillas}\label{app:clean}

\key{Compression at a cut.}
Write $C(0)=SU$, with prefix $U$ up to the cut and
suffix $S$ after it. Since
$UJ=e^{i\phi(0)}S^\dagger J$, every local Pauli $P$
has the same compressed image from either end,
\[
 J^\dagger U^\dagger P UJ=J^\dagger S P S^\dagger J .
\]
For a physical Pauli, compression kills any term with
an ancillary $X$ or $Y$ and deletes all ancillary $I,Z$
factors otherwise. It cannot increase Pauli weight.
Surviving anticommuting labels still anticommute since
their ancillary factors commute.

\key{First-order coverage.}
Mark the union of the nonidentity logical Pauli supports
of these images at each cut. The compressed product
$J^\dagger C(0)^\dagger C(\theta)J$ is the target up to
phase. The expansion in Appendix~\ref{app:witness} is
an algebraic identity for any $C(0)$. Under the little-$o$
hypothesis its terms of degree at least two have total
norm $o(|\theta|)$ for each fixed circuit. Thus every
nonidentity label of $H$ must be marked somewhere.
Indeed the magnitude of its coefficient in the target
is $|\theta|\,|c_P|+o(|\theta|)$, independently of phase.

The endpoint sets are precisely the one-site data
labels. Local gates preserve the marked set because
they preserve the local span. At a CNOT, compare both
sets in its input frame. Only the two anticommuting
families of Appendix~\ref{app:frames} can contribute to
their symmetric difference. For each family use the
prefix or the suffix, whichever contains fewer
non-Clifford gates at zero. The CNOT itself is Clifford.
The three-permutation cover of Appendix~\ref{app:frames}
gives at most $3^{\floor{t/2}}$ anticommuting families
per original family, even after compression. Each has
spectral weight at most one. Repeated images can only
reduce the weight of the union. As the endpoints agree,
the entry and exit count gives
$\act(H)\le m+k3^{\floor{t/2}}$.

\key{The two sharp counts.}
For $t_0=0$ at most two members of any commuting target
set can change membership per CNOT. For $H_*$ count
only the $M-1$ initially nonlocal labels of
$\mathcal T$ in Appendix~\ref{app:frames}, with $M=2^{m-1}$.
At the first CNOT any new label is supported on its
two wires before compression, since the preceding gates
are local. If either wire is ancillary, no nonlocal data
label can appear. For two data wires only their $ZZ$
label in the original basis can be a new diagonal label.
Thus $2(M-1)\le1+2(k-1)$, giving $k\ge M$.

For the excitation all $M$ labels have data weight $m$.
A local Pauli propagated across $h$ CNOTs has weight
at most $1+h$, also after compression. By the cut identity
a marked target therefore needs at least $m-1$ CNOTs on
\emph{each} side. Numbering CNOTs from one, all changes
occur from $m-1$ through $k-m+2$ inclusive. Each label
enters and leaves, so $2M\le2(k-2m+4)$. The constructions
in Sec.~\ref{sec:construction} and Appendix~\ref{app:excitation}
attain both bounds.

\key{Higher orders.}
An ancilla incident on no CNOT evolves independently.
Exact return forces its final state to equal $\ket0$ up
to phase, so it may be discarded. At most $2k$ ancillas
remain. Combining local gates between incident CNOTs
leaves at most $(m+2k)+2k=N_{\rm loc}$ slots, without increasing
either budget. The tail above degree $q$ is
$O(|\theta|^{(q+1)\alpha})=o(|\theta|)$.
In each retained monomial discard scalar insertions
and specify the remaining $j$ slots and one of three
Pauli axes at each. This gives at most $\binom{N_{\rm loc}}{j}3^j$
choices. The case $j=0$ contributes only a scalar.

It is important to multiply on the physical register
before compressing. In fact, a whole monomial incurs
the factor $3^t$ only once. Let $g$ be the number of gates and write
$G_1,\ldots,G_g$ for their zero-angle settings in time
order. Let $P_i$ be the selected Pauli immediately
before $G_i$, or $I$ when none is inserted. Define
$B_i$ by sweeping
backwards from $B_g=I$ via
\[
 B_{i-1}=G_i^\dagger B_iG_i P_i .
\]
Telescoping gives
$B_0=C(0)^\dagger G_gP_g\cdots G_1P_1$, precisely
the ordered product of the propagated insertions.
Right multiplication by a Pauli permutes labels up to
phase. Each non-Clifford conjugation can triple support
and is encountered only once. Thus $J^\dagger B_0J$
has at most $3^t$ labels. Any nonidentity label absent
from the union through degree $q$ has coefficient
$o(|\theta|)$ and cannot occur in $H$. Summing over
the choices proves Eq.~\eqref{eq:clean}.

\section{Circuits attaining the variational trade-off}\label{app:var}

With slot list budget $w$, choose $p=\floor{\log_2 w}$
controls for the fixed block. The remaining $r=m-1-p$
controls have $N_r=2^r$ binary words.
For Eq.~\eqref{eq:target} use the fixed test in
Eq.~\eqref{eq:outer} on $p$ controls and the exact Gray
circuit on the remaining $r$. Each variable axis is
a target $Z$ times a parity, possibly conjugated by
the test. This conjugation multiplies it by
$I-2\Pzero{p}$ on the tested controls for $p>0$.
There are at most $2^p$ Pauli terms per slot.
The circuit costs $O(p+N_r)$ CNOTs and is exact.

For the energy example we prepare, for $|\theta|\le\pi/4$,
\[
 \cos\theta\ket{0^m}-\sin\theta\ket v .
\]
This path has unit speed, initial slope $-2$ and reaches
the ground energy $-1$ at $\pi/4$. Reserve $p$ wires
for Hadamards controlled by the first wire. Apply this
fixed operation before and after the following circuit
on the first wire and the remaining $r$ flags. The
first copy fixes the input and ensures closure to the
identity on the full register at zero. Each controlled
Hadamard costs one CNOT by a local change of basis.

Write $c=\cos\theta$ and $s_\theta=\sin\theta$.
Use $P_j=s_\theta^2+2^{-j}c^2$ for the probability of
the all-zero prefix after preparing $j$ flags, with
$P_0=1$. The final amplitudes are nonnegative, with
probability $P_r$ at zero and $c^2/N_r$ on each other word. On flag $j=1,\ldots,r$ apply a Hadamard
and, conditional on all earlier flags being zero, apply
the following rotation with exponent $\beta_j-\pi/4$.
\[
 e^{-i(\beta_j-\pi/4)Y_j},\qquad
 \sin\beta_j=\frac{2^{-j/2}c}{\sqrt{P_{j-1}}},
 \quad 0\le\beta_j\le\pi/2 .
\]
The all-zero prefix retains probability $P_j$ and
each other prefix has probability $2^{-j}c^2$.
Conditional on the zero flag word apply $e^{-iuY}$
on the first wire with $\tan u=-\sqrt N_r\tan\theta$
and $|u|<\pi/2$. This gives
$c\ket0\ket+^{\otimes r}-s_\theta\ket1\ket{0^r}$.
Apply Hadamards to the flags. The final controlled
Hadamards on the reserved wires finish the preparation.

Use Eq.~\eqref{eq:gray} in the $Y$ basis for each
conditional rotation. The flag corrections are even
in $\theta$ and vanish at zero. Only the $N_r$ target
rotations contribute to the initial velocity. The Gray
masks give distinct flag parities on $\ket+^{\otimes r}$,
which the final Hadamards map to distinct words.
The $p$ reserved wires then spread each response
over exactly $2^p$ basis states. The lists are disjoint.
For $r\ge1$ the flag corrections cost $N_r-2$ CNOTs
and the target costs $N_r$. For $r=0$ neither needs
a CNOT. In both cases the total is $2p+2N-2$.
The construction is differentiable near zero. No
dimension-independent bound on aggregate sensitivity
is imposed in Eq.~\eqref{eq:vartrade}.

\end{document}